\pdfoutput=1
\documentclass[sigconf,10pt,nonacm]{acmart}
\usepackage{enumitem}

\usepackage{amsmath}
\usepackage{booktabs}
\usepackage{pifont}  %
\newcommand{\cmark}{\ding{51}}
\newcommand{\xmark}{\ding{55}}
\newcommand{\pmark}{$\circ$}
\usepackage{xspace}
\usepackage{subcaption}
\usepackage{tikz}
\usetikzlibrary{arrows.meta,positioning,shapes.geometric}
\usepackage{pgfplots}
\pgfplotsset{compat=1.18}

\usepackage{hyperref}
\usepackage{url}
\setcopyright{none}
\acmDOI{}
\acmISBN{}
\acmConference{}{}{}
\acmYear{}
\copyrightyear{}
\newcommand{\wilog}{\textsc{WiMLoGeR}\xspace}

\newif\ifdraftnotes
\draftnotesfalse

\title{\wilog: Spatially Resolved Multi-Person Gesture Recognition with Distributed Radar}
\author{Aritrik Ghosh}
\authornote{Both authors contributed equally to this research.}
\affiliation{%
  \city{UMD}
  \country{USA}}
\email{aghosh98@umd.edu}
\author{\mbox{Vijay Kumar Singh}}
\authornotemark[1]
\affiliation{%
  \city{IIIT Delhi}
  \country{India}}
\email{vijaysi@iiitd.ac.in}
\author{Mukulika Maity}
\affiliation{%
  \city{IIT Madras}
  \country{India}}
\email{mukulika@cse.iitm.ac.in}
\author{Nirupam Roy}
\affiliation{%
  \city{UMD}
  \country{USA}}
\email{niruroy@umd.edu}

\newcommand{\squishlist}{
	\begin{list}{$\bullet$}
		{  \setlength{\leftmargin}{+0.15in}
		} }
\newcommand{\squishend}{
	\end{list} }

\newcounter{squishenumi}
\newcommand{\squishenum}{
	\begin{list}{(\arabic{squishenumi})}
		{ \usecounter{squishenumi} \setlength{\leftmargin}{+0.21in}
		} }

\begin{document}

\begin{abstract}
Jointly recognizing the gestures of multiple people and where each occurs enables a range of applications in shared spaces, including location-specific device control, behavior monitoring, and anomaly detection. Achieving this with wireless signals raises three intertwined challenges: which regions can be told apart depends on the collective geometry of the transceivers, the reflections of people gesturing at the same time overlap and the same gesture looks different from each sensing viewpoint, and training a model for every deployment is prohibitively labor-intensive. We propose \wilog, a camera-free distributed radar built from commercial off-the-shelf (COTS) ultra-wideband modules that addresses these challenges. A geometry-aware placement optimizes the transceiver positions and derives tessellated zones that the resulting transmitter--receiver pairs can distinguish. A zone-conditioned, Doppler-aware neural beamformer fuses the observations, associating concurrent gestures with their zones. The system is trained on physics based elector magnetic  simulation for radar systems and transferred to real hardware through a sim-to-real transformation. In simulation, \wilog reaches F1-scores of 96\% at unseen scenarios; in real-world experiments with up to four people gesturing simultaneously, it achieves 71\% zero-shot, without labeled real-world data, and 91\% with only eight labeled samples.
\end{abstract}

\maketitle

\section{Introduction}

Recognizing a gesture and identifying where it occurs are two distinct sensing problems. While wireless sensing has made significant progress on the former, jointly recognizing and spatially attributing multiple concurrent gestures presents a more complex challenge. 
The objective is to determine which gesture occurs in which region of the space, even when their wireless signatures overlap. Critically, the placement of the sensing devices determines both which spatial regions can be distinguished and how human motion manifests in wireless measurements. 
This coupling between sensing geometry, spatial location, and gesture representation makes deployability a scientific challenge rather than an engineering exercise, as each new installation may require rethinking the sensing configuration and relearning gesture representations. We ask whether a distributed wireless infrastructure can be systematically configured to recognize and spatially attribute concurrent gestures without tracking individuals or extensive deployment-specific training.

Spatial attribution of human gestures opens up a range of sensing applications in shared physical spaces. 
In a smart home, it could add spatial context to voice interfaces, letting an occupant point at a light while saying “turn that on,” or letting several occupants control different appliances at once. 
In assisted living, knowing where a resident signals for help or behaves unusually could help caregivers respond. 
In public spaces, records of activities and their locations could reveal recurring interaction patterns, changes in crowd behavior, and regions where people frequently seek assistance. 
Cameras provide rich visual context but struggle with concurrent gestures under mutual occlusion, restricted fields of view, and unfavorable perspectives, and they capture far more personal information than these applications require, including the identities of incidental occupants, which makes long-term monitoring intrusive. 
Wireless sensing can realize these capabilities without capturing visual identities, requiring carried devices, or relying on unobstructed views.

Wireless sensing has made substantial progress toward this vision (\S~\ref{sec:related}): gestures can be recognized across domains~\cite{zheng2019widar,xiao2021onefi} and learned from synthesized RF data~\cite{chen2023rfgenesis,zhang2022synmotion}, the activities of multiple people can be told apart~\cite{hu2023musefi,sen2024mars}, and distributed observations resolve spatial ambiguity and occlusion~\cite{wilson2010radio,canil2024oracle,guendel2024multipath}. Yet the geometry of these observations remains coupled with both the spatial distinguishability of activities and their motion signatures, raising a question fundamental to deployment: \textit{Can we systematically configure a wireless sensing infrastructure to distinguish activities occurring in different regions while reducing the dependence of gesture recognition on the geometry of each installation?}

Realizing such an infrastructure presents three intertwined challenges. First, spatial proximity does not imply similar wireless observations, nor does physical separation guarantee distinguishability: spatial discrimination depends on the collective geometry of the links, and adding devices may yield redundant rather than complementary observations. Second, reflections from different individuals overlap, particularly at similar ranges or along similar paths~\cite{zhang2022quantifying}, and a person clearly observed on one link may be weak or occluded on another. The same gesture thus produces different range–Doppler signatures across links, and the same region appears at a different range on each; combining links directly admits reflections from neighboring regions, although links are not equally informative about a region. Third, because these representations depend on room geometry, radio placement, and human positions, training per deployment is prohibitively labor-intensive. These challenges call for an architecture that exploits geometry for spatial discrimination while reducing its influence on gesture recognition.

Our approach, \wilog, exploits the complementary roles of sensing geometry in spatial discrimination and human motion characterization. A geometry-aware deployment strategy characterizes locations by their bistatic range fingerprints, optimizes transmitter and receiver placement for complementary observations, and derives tessellated spatial zones from what the resulting links can distinguish. A Doppler-aware fusion mechanism conditioned on each tessellated spatial zone then uses the propagation geometry to extract candidate reflections from each region and learns how much each range bin and link contributes, producing motion representations for a shared gesture recognizer; \wilog thus associates concurrent gestures with their regions without localizing or tracking individuals. 
Finally, physics-based simulation and a hardware-aware signal transformation let models train on synthetic gestures, reducing the labeled measurements needed at each site. We realize \wilog on commodity UWB radios~\cite{ma2022involving}, with distributed synchronization and signal alignment across the bistatic links. 
Experiments recognize concurrent gestures from up to four people in physical deployments, electromagnetic simulations scale to eight simultaneous users, and simulation-trained models recognize real gestures without labeled data and improve substantially with a handful of labeled examples.

\wilog contributions are:
\squishlist
  \item \textbf{A Geometry-aware Tx-Rx Placement Providing Distinguishable Links:} The placement optimizes transmitter and receiver positions and derives tessellated spatial zones from what the resulting links can distinguish.
  \item \textbf{Doppler-aware Neural Beamformer for Tessellated Spatial Zones:} A zone-conditioned, Doppler-aware neural beamformer that associates concurrent gestures with their tessellated spatial zones without localizing or tracking individuals.
  \item \textbf{Sim-to-real Pipeline:} A simulation-to-real pipeline that achieves F1-scores of 71\% zero-shot and 91\% with eight labeled samples per gesture on COTS UWB hardware.
  \item \textbf{Multi-person Gesture Dataset:} A multi-person UWB gesture dataset from real world rooms and their simulations, will be open-sourced.
\squishend  
\section{Related Work}\label{sec:related}

\noindent\textbf{Radar-Based Gesture Recognition:}
Existing studies have explored RF-based gesture recognition using range, Doppler, and angle information, from whole-body Wi-Fi gestures~\cite{pu2013wisee,venkatnarayan2018wimu} to mmWave recognition of air-writing and mid-air gestures~\cite{ahmed2022radar,palipana2021pantomime}. Recent systems handle multiple people by separating or suppressing concurrent users~\cite{yu2022sodar,jin2024rodar,han2025robust,song2026multitarget} or by tracking and sensing each person~\cite{sen2024mars,mmmulti2025,xue2022m4esh,hu2023musefi,peng2026enabling}, within the limits set by the physical separability of their reflections~\cite{zhang2022quantifying}. These approaches, however, do not associate concurrent gestures with predefined spatial zones.

\noindent\textbf{Distributed Radar Sensing and Deployment:}
Radars at different positions observe a person from several directions, so a motion that is weak or hidden in one view often remains visible in another. This multi-view principle has improved activity recognition~\cite{waqar2023direction,zhu2022continuous,guendel2022distributed,guendel2024multipath,wang2026dynamic,isnaini2026domain,ning2026simultaneous}, vital-sign monitoring~\cite{li2025medusa}, and sensing under occlusion~\cite{sun2026muldar,gong2025seradar}, and networks of links have localized and tracked device-free people~\cite{wilson2010radio,bocca2014multiple,chen2023environment,canil2024oracle} and monitored occupancy and crowds~\cite{vales2024iot,pallaprolu2024crowd}. UWB, which \wilog uses, already supports imaging inside walls and sensing in consumer devices~\cite{zheng2021siwa,ma2022involving}. \wilog builds on the multi-view idea to reduce occlusion among concurrent users. Sensor placement in prior systems serves coverage or tracking~\cite{chen2024roadside}; how the transmitter--receiver geometry determines the separability of zones has received little attention.

\noindent\textbf{Generalization and Synthetic Training Data:}
Models trained in one setting degrade when the room, the user's position, or the hardware changes. Prior work addresses this with virtual samples for unseen positions~\cite{virmani2017wiag}, domain-independent features~\cite{zheng2019widar,jiang2018ei}, sensing-quality characterization~\cite{gao2022robust}, and one-shot adaptation~\cite{ding2020rfnet,xiao2021onefi}, or reduces the need for real measurements by generating training data through physics-based simulation, motion synthesis, or diffusion models~\cite{chen2023rfgenesis,zhang2022synmotion,chi2024rfdiffusion}. \wilog follows the latter direction: it trains on simulation and transfers to the deployment through the simulation-to-real transformation of \S.~\ref{sec:sim2real}.

\section{System Design}
\label{sec:overview}

\begin{figure*}
    \centering
    \includegraphics[width=\linewidth] {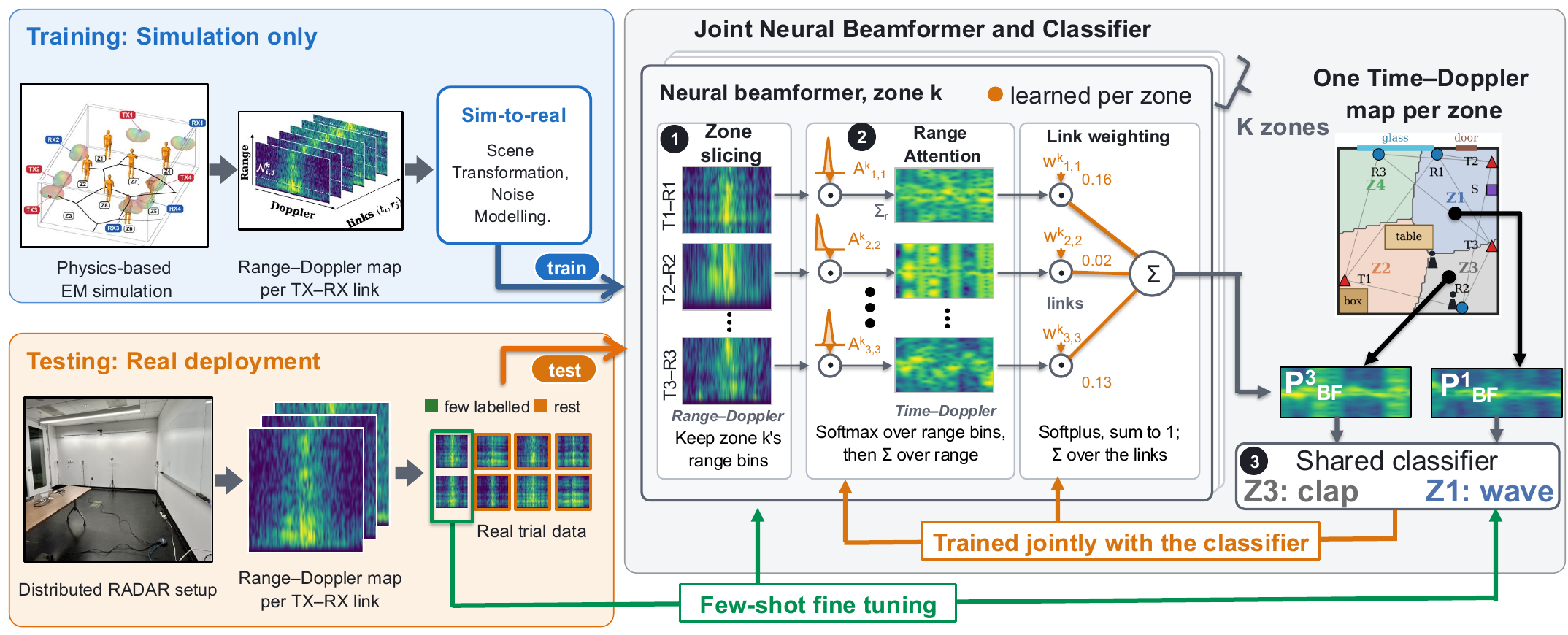}
    \vspace{-0.25in}
    \caption{Overview of \wilog. Training uses simulated range--Doppler maps (one per link), the sim-to-real transformation and few-shot fine-tuning carry the model to the real deployment.}
    \label{fig:overview}
\end{figure*}

Deploying multi-user gesture recognition in a room involves three
practical decisions: where to mount the devices, how to associate each
gesture with a place when several people move at once, and how to
obtain the data needed to train the recognizer. \wilog addresses these
decisions together for a fixed, wall-mounted installation. It reports
a gesture label for each monitored tessellated spatial zone (hereafter, zone), allowing people to
gesture at different positions within their respective zones.

Given the room geometry and candidate device counts, \wilog computes
a mounting layout, derives the zones from that layout, and precomputes
the range bins corresponding to each zone on each link. The fusion
and classification model is trained with simulated data and transferred
to the deployed system using the transformation in
\S.~\ref{sec:sim2real}. During operation, \wilog extracts each
zone's observations using the precomputed range bins, combines the
views using zone-specific weights, and classifies the fused
time--Doppler map using one shared classifier.

\subsection{Task and Design Challenges}
\label{sec:task}

We partition the monitored floor area $\mathcal{A}$ into $K$
disjoint zones $\mathcal{Z}=\{\mathcal{Z}_1,\ldots,\mathcal{Z}_K\}$.
For each observation window, \wilog outputs a predicted gesture label $\hat{y}_k$ for every zone $\mathcal{Z}_k$, $k=1,\ldots,K$.
We assume at most one person per zone and one gesture per
person in an observation window. Designing such a system poses several challenges:

\noindent\textbf{(a) Planning a Wall-Mounted Installation for Zone-Level
    Recognition:}
    Adding links offers little spatial discrimination when their range
    measurements vary together. The installation must provide diverse
    views and yield zones that are contiguous and large enough for people
    to gesture in. Coverage and tracking motivate prior deployment designs~\cite{chen2024roadside,canil2023oracle}. Here, the placement
    must make simultaneous activity in different zones distinguishable,
    and the resulting zones must be usable floor regions. \wilog
    searches wall placements for distinct range views and derives the
    zones from what the selected links can distinguish (\S.~\ref{specitial_zone_device_placement}).

    \noindent\textbf{(b) Associating a Gesture with a Tessellated Spatial Zone:} Recognizing simultaneous gestures and associating them with zones are distinct requirements. Prior systems have demonstrated concurrent-user gesture recognition~\cite{venkatnarayan2018wimu,yu2022sodar}, while distributed radar systems have been used to recognize gestures along with multi-target tracking~\cite{ning2026simultaneous}. In \wilog, the environment is tessellated into zones, and the zone label is already known. The challenge is to recognize the gesture within that zone. A person's position may change within the same zone, altering the observed ranges across different links. \wilog uses the full extent of the zone to precompute its range bins on every link. These bins let the system associate observations with zones without estimating each person's coordinates in every window (\S.~\ref{sec:distributed_observations}).

    \noindent\textbf{(c) One Recognizer
    Across the Room for Distributed Installation:}
    Prior distributed systems combine observations from multiple radars
    to improve recognition~\cite{guendel2024multipath,wang2026dynamic,isnaini2026domain}.
    In our setting, the range extent and motion sensitivity of each
    link vary by zone. A view that captures a strong Doppler signature
    in one zone can be weakly sensitive to the same motion elsewhere.
    \wilog handles this in zone-specific fusion. The
    fused maps have a common shape, so every zone can use the same
    gesture classifier (\S.~\ref{neural_fusion}--\ref{gesture_classification}).

    \noindent\textbf{(d) Reducing Labeled Data Collection at the Deployment Site:}
    A real-data training campaign can require people to repeat each
    gesture at different positions across the zones. Synthetic RF
    training data offer a way to reduce that collection
    burden~\cite{chen2023rfgenesis,chi2024rfdiffusion}. The model must
    still operate on measurements from the physical devices. \wilog
    trains on simulated data and uses a simulation-to-real
    transformation to transfer the trained pipeline to the deployment
    (\S.~\ref{sec:sim2real}).

Next, we elaborate on how \wilog addresses these challenges.
Fig.~\ref{fig:overview} presents an overview.

\subsection{Bistatic Sensing Model}
\label{sec:sensing_model}

\wilog distributes its transmitters and receivers along the room walls, so every pair $(t_i,r_j)$ operates as a bistatic radar. A reflection from location $p$ travels from $t_i$ via $p$ to $r_j$, and all locations with the same total path length lie on an ellipse with foci $t_i$ and $r_j$. One link thus confines a reflection only to that ellipse, whereas links at different positions produce differently oriented ellipses whose intersections narrow down its origin. Motion at $p$ changes the path length fastest along the bisector of the bistatic angle $\beta_{ij}(p)$, normal to the ellipse, with a sensitivity proportional to $\cos(\beta_{ij}(p)/2)$; motion tangent to the ellipse produces no Doppler shift. Since each link has its own ellipse and bisector at a given location, the same gesture produces different range--Doppler signatures on different links, and \wilog keeps every link separate until zone-specific fusion.

\subsection{Device Placement and Tessellation}
\label{specitial_zone_device_placement}

\begin{figure}[t]
    \centering
    \resizebox{\linewidth}{!}{\input{Text_files/Figures/zone_room3d.tex}}\\[4pt]
    \includegraphics[width=\linewidth]{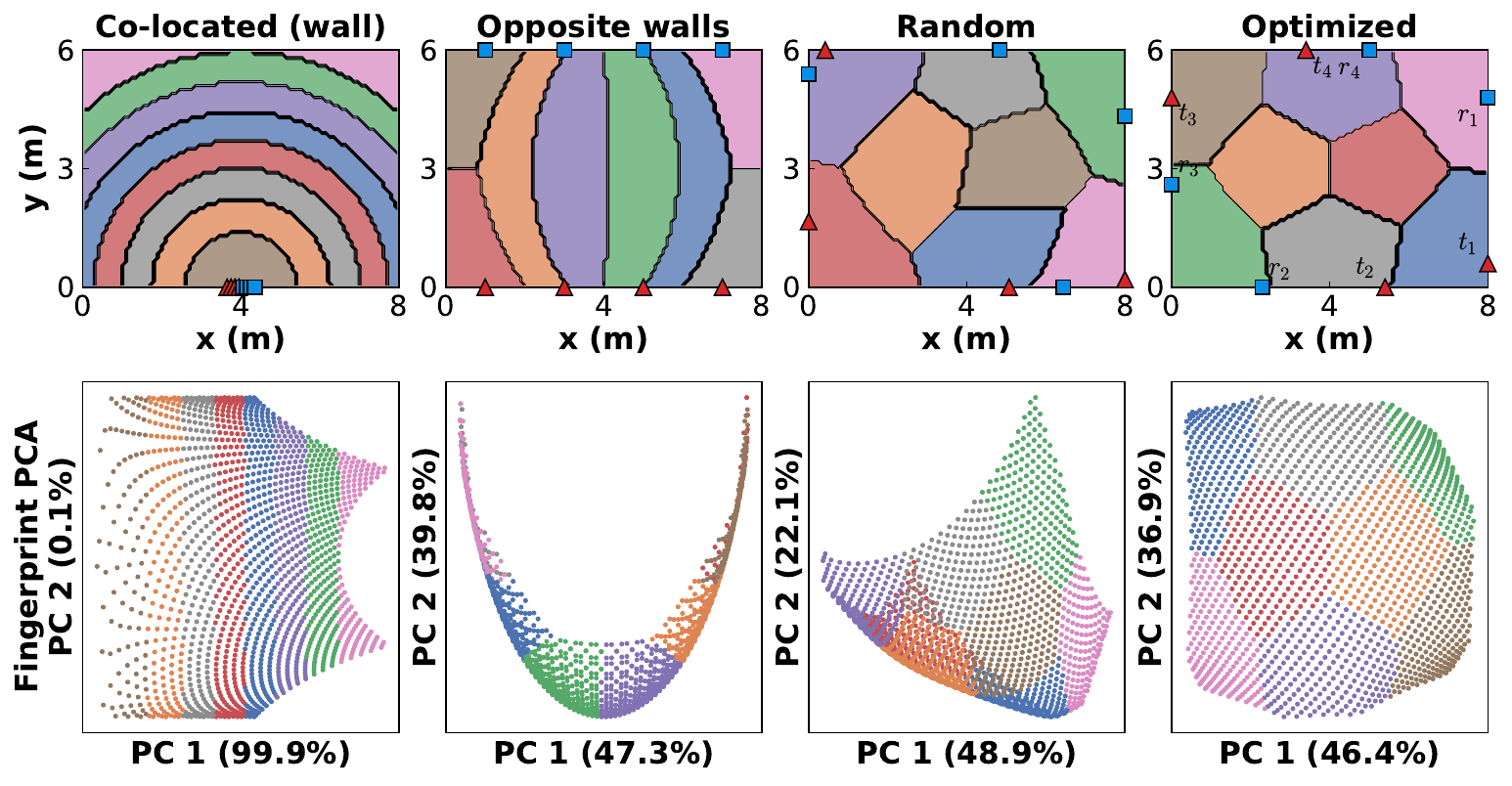}
    \Description{Top: two 3D rooms, one with all devices together on one wall giving ring-shaped zones, one with devices spread along the walls giving compact zones, linked by an arrow labeled placement optimization. Bottom: zone maps and fingerprint projections for four placements.}
    \caption{Effect of device placement on the tessellated spatial zones ($8\times6$~m room, $N_T=N_R=4$, $K=8$). Co-located devices see each location from nearly one direction, so the zones form rings; the optimized placement spreads the variance and  yields optimized zones.}
    \label{fig:zone_room3d}
    \label{fig:zone_layouts}
\end{figure}

To obtain spatially distinct observations from wall-mounted devices (Challenge~1), we first optimize the device positions and then group floor locations by how the resulting links observe them. Let $\mathcal{T}=\{t_1,\ldots,t_{N_T}\}$ and $\mathcal{R}=\{r_1,\ldots,r_{N_R}\}$ denote the transmitter and receiver positions along the room walls, so that each pair $(t_i,r_j)$ forms a bistatic link in $\mathcal{L}=\mathcal{T}\times\mathcal{R}$. A reflection from location $p$ in the monitored area $\mathcal{A}$ travels a path of length
\begin{equation}
\label{bistatic_length_equation}
d_{ij}(p)=\|p-t_i\|_2+\|p-r_j\|_2
\end{equation}
over link $(t_i,r_j)$, and stacking the path lengths over all links gives the bistatic range fingerprint $\boldsymbol{\phi}(p)\in\mathbb{R}^{N_TN_R}$ of $p$.
Locations with similar fingerprints are hard to separate by range. Co-located devices see every location from nearly one direction (Fig.~\ref{fig:zone_room3d}), so their path lengths change together and only the distance from the devices is resolved; we therefore place devices so that locations have clearly different fingerprints.

\noindent\textbf{Selecting Device Positions:}
We combine three scores. The spread score $S_{\mathrm{spread}}=0.5S_{\mathrm{uniform}}+0.5\min(2S_{\mathrm{sep}},1)$ rewards devices spread evenly along the walls ($S_{\mathrm{uniform}}$ decreases with the largest gap between neighboring devices along the perimeter) and transmitters kept away from receivers ($S_{\mathrm{sep}}$ is the mean nearest transmitter--receiver distance divided by the room diagonal). The range score $S_{\mathrm{range}}$ is the average fraction of links that separate two random locations $p_a$ and $p_b$ at least $1$~m apart, i.e., satisfy $|d_{ij}(p_a)-d_{ij}(p_b)|>\Delta R$, where $\Delta R=c/(2B)$ is the range resolution for bandwidth $B$. The direction score $S_{\mathrm{dir}}$ is the circular variance, across links, of the direction $\nabla d_{ij}(p)$ in which the path length grows fastest, and rewards links that observe a location from different directions. The objective is $J=(0.4S_{\mathrm{spread}}+0.4S_{\mathrm{range}}+0.2S_{\mathrm{dir}})\times{[1+\eta(N_T+N_R-N_{\min})]}$,
where $\eta=0.02$ adds a small bonus per device beyond the minimum count $N_{\min}$. We search wall positions at least $0.1$~m apart with the Tree-structured Parzen Estimator and CMA-ES refinement, keeping the best placement per device count.

\noindent\textbf{Forming Usable Tessellated Spatial Zones:}
Grouping floor points by their range fingerprints ties the zone boundaries to what the installed links can distinguish. For the selected placement, we compute $\boldsymbol{\phi}(p)$ on a $0.1$~m grid $\mathcal{P}$ over $\mathcal{A}$, standardize each link's path lengths, and cluster the grid points with K-means into $K=8$ zones, $\mathcal{Z}_k=\{p_n\in\mathcal{P}\mid z_n=k\}$, where $z_n$ is the cluster label of $p_n$. A person may gesture anywhere inside a zone. In Fig.~\ref{fig:zone_layouts} (bottom), co-located devices give ring-shaped zones whose fingerprints vary along a single direction, whereas the optimized placement yields compact zones. We assess separation in fingerprint space with the silhouette score and check that each zone is connected and large enough for a person to gesture; \S~\ref{sec:sim_eval} evaluates whether the zones support simultaneous gesture recognition. The zones then fix, for each link, the range bins used as model input (\S~\ref{sec:distributed_observations}). Because training data vary the person's position within each zone, inference does not need the person's exact position.

\subsection{Per-Zone Range--Doppler Extraction}
\label{sec:distributed_observations}
\label{sec:zone-extraction} %

To let a person gesture throughout a zone (Challenge~2), we configure
each link using the range interval of the full zone. This interval
is computed from the installed layout and reused for every window,
so the sensing pipeline can select bins without locating the person
first. At runtime, time-multiplexed transmissions let the
receivers attribute each frame to one transmitter. All receivers
listen during each transmission, so every transmitter--receiver pair $(t_i,r_j)\in\mathcal{L}$ forms its own bistatic link (Fig.~\ref{fig:overview}). Each received frame gives a channel impulse response (CIR) along range (fast time), and consecutive frames (slow time) stack into one range--slow-time matrix per link. After removing each range bin's static component, a Fourier transform over windows of slow time turns each link's matrix into complex range--Doppler maps (RDMs; Fig.~\ref{fig:overview}, left),
$X_{i,j}\in\mathbb{C}^{T\times N_r\times N_d},$
with $T$ frames, $N_r$ range bins, and $N_d$ Doppler bins.

For each zone $\mathcal{Z}_k$ and link $(t_i,r_j)$, the path lengths $d_{ij}(p)$ of the points in the zone span an interval that maps to a set of range bins $\mathcal{N}^{k}_{i,j}$ (dashed lines in Fig.~\ref{fig:overview}, left). Keeping only these bins gives the zone-specific RDM sequence $X^{k}_{i,j}\in\mathbb{C}^{T\times|\mathcal{N}^{k}_{i,j}|\times N_d}$ of each link,
so that zone $\mathcal{Z}_k$ is represented by $\{X^{k}_{i,j}\}_{(t_i,r_j)\in\mathcal{L}}$ (Fig.~\ref{fig:overview}, step~1). Using an interval accommodates changes in the person's position within
the zone. Two zones can map to overlapping bins on a link, so this
step selects candidate observations for each zone; \S~\ref{neural_fusion} combines them across links.

\subsection{Doppler-aware Neural Beamforming}
\label{neural_fusion}

To use the same installed links across zones (Challenge~3), \wilog
learns a separate set of fusion weights for each zone
(Fig.~\ref{fig:overview}, center). Device and zone coordinates provide a
starting point for the weights. Gesture supervision then determines
how much each view contributes to recognition.

A target at position $p$ moving with velocity $\mathbf{v}$ appears on link $(t_i,r_j)$ at the bistatic Doppler frequency
\begin{equation}
f_{D,ij}=-\frac{1}{\lambda}
\left(
\frac{p-t_i}{\|p-t_i\|_2}
+
\frac{p-r_j}{\|p-r_j\|_2}
\right)^{T}\mathbf{v},
\label{eq:bistatic_doppler}
\end{equation}
where $\lambda$ is the carrier wavelength. The projection onto the velocity direction explains why the same motion can produce different Doppler shifts across links.

\noindent\textbf{Weighting Range Bins within a Link:}
The extracted bins can contribute unequally to recognition. We learn
a weight for each bin and retain the time and Doppler axes.
We combine observations in the power domain, $P^{k}_{i,j}=|X^{k}_{i,j}|^2$, and collapse each link's range bins with attention weights $A^{k}_{i,j}(r)$:
\begin{equation}
\widetilde{P}^{k}_{i,j}(t,d)=\sum_{r\in\mathcal{N}^{k}_{i,j}}A^{k}_{i,j}(r)\,P^{k}_{i,j}(t,r,d),
\label{eq:range_attention}
\end{equation}
where $t$ and $d$ index the RDM frames and Doppler bins. The weights are a softmax over learnable logits, so they are non-negative and sum to one over $\mathcal{N}^{k}_{i,j}$. The logits start as a Gaussian centered on the range bin of the zone center, and training can shift attention to more informative neighboring bins.

\noindent\textbf{Weighting Links within a Tessellated Spatial Zone:}
The relative positions of the zone, transmitter, and receiver affect
how strongly a link responds to motion. Each link receives a weight $w^{k}_{i,j}$, initialized from its bistatic Doppler sensitivity (Eq.~\eqref{eq:bistatic_doppler}) to motion from the zone center toward the room center, and kept positive and summing to one by a Softplus followed by normalization. The beamformed map of zone $\mathcal{Z}_k$ is
\begin{equation}
P^{k}_{\mathrm{BF}}(t,d)=\sum_{(t_i,r_j)\in\mathcal{L}}w^{k}_{i,j}\,\widetilde{P}^{k}_{i,j}(t,d).
\label{eq:beamformed}
\end{equation}
The weighted sum produces one time--Doppler map for each zone.
The range and link weights are learned per zone and shared across
observation windows. We train them jointly with the classifier using
cross-entropy loss, allowing the gesture labels to refine the
geometry-based initialization. Next, we discuss the gesture classifier.

\subsection{Gesture Detection}
\label{gesture_classification}

To use one classifier across zones (Challenge~3), \wilog converts each beamformed map to decibels, limits it to a $40$dB dynamic range, and resizes it to $64\times64$ by bilinear interpolation, giving $U_k$. The zone-specific beamformer absorbs differences in range extent and link geometry, so the shared classifier receives the same input shape for every zone and learns gesture patterns from the time--Doppler maps.

The classifier $\mathcal{C}_{\psi}$ is a convolutional neural network (CNN) with four blocks of $32$, $64$, $128$, and $256$ channels; each block has two $3\times3$ convolutions with batch normalization and ReLU, followed by channel and spatial attention and max pooling. Adaptive average pooling, a $128$-unit fully connected layer with ReLU and dropout ($0.5$), and a final fully connected layer give the softmax probabilities $\mathbf{p}_k$ for zone $\mathcal{Z}_k$; the most probable gesture $\hat{y}_k$, paired with its zone, gives the output defined in \S~\ref{sec:task}.

\noindent\textbf{Training for Deployment:}
We address the need for labeled gesture measurements (Challenge~4) by training the fusion weights and the shared classifier on simulated gestures; the sim-to-real transformation (\S~\ref{sec:sim2real}) supports transfer to the physical deployment.
\label{sec:deployment}

\section{Data, Training, and Deployment}

We generate labeled multi-person trials in simulation and record
synchronized UWB measurements in a physical deployment. Simulation
lets us vary gesture assignments, positions, and orientations under
controlled conditions. The physical deployment provides empty-room
measurements for channel characterization and CIR alignment, and labeled
gesture trials for evaluating and adapting the recognizer. Both pipelines
produce per-link range--Doppler maps (RDMs). The training and inference
protocol below describes how we use them for zone-level recognition.

\subsection{Simulation-Based Data Generation}
\label{sec:simulation}

\begin{figure*}[t]
    \centering
    \IfFileExists{Text_files/Figures/sim_banner.pdf}{%
        \includegraphics[width=\textwidth]{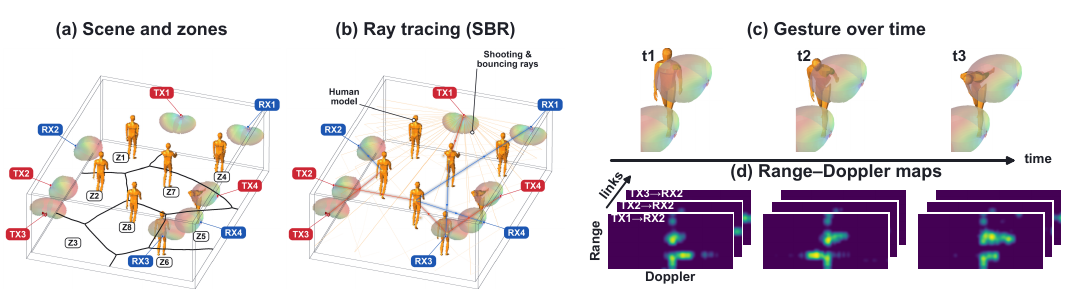}%
    }{\fbox{\parbox[c][4.5cm][c]{0.95\textwidth}{\centering Upload \texttt{sim\_banner.pdf} to Text\_files/Figures}}}
    \Description{Four panels of the HFSS simulation: a room with transmitters, receivers, people and zone boundaries; the same room with shooting and bouncing rays; one person bending forward at three instants; and range-Doppler maps at those instants, stacked over links.}
    \caption{Simulation in Ansys HFSS SBR+. (a)~The $8\times6$~m room with four transmitters, four receivers, and people in eight tessellated spatial zones. (b)~Shooting and bouncing rays. (c)~A person bending forward at three instants. (d)~Simulated range--Doppler maps over time, stacked over the links.}
    \label{fig:sim_banner}
\end{figure*}

\noindent\textbf{Scene Design and Construction:}
\label{sec:sim_design}
We simulate an $8\times6$\,m room, sized to leave space for participants to extend both arms in the densest configuration of eight people.
Since the number of people sets the number of zones, and the zones set the antenna positions (\S.~\ref{specitial_zone_device_placement}), we use two layouts, both with four transmitters and four receivers (16 links). The four-zone layout hosts two or four people, with antennas placed so that its zones replicate those of Room~1 (\S.~\ref{sec:hw-boards}); the eight-zone layout hosts eight people, with antennas at the optimized positions of Fig.~\ref{fig:zone_room3d}.

Each scene is built in Ansys HFSS SBR+\footnote{\url{https://ansys.synopsys.com/en-in/products/electronics/ansys-hfss\#tab1-2}} from the room geometry, the antenna positions, and animated human models (Fig.~\ref{fig:sim_banner}). The room surfaces range from marble to plywood, glass, and wood, covering the absorption and reflection of real indoor rooms; the human models carry the electrical properties of the human body, and every antenna uses a radiation pattern modeled on the UWB module of our hardware (Qorvo DWM3001C). The people perform eight gestures: \emph{G1} waving hands fast, \emph{G2} waving hands slowly, \emph{G3} clapping, \emph{G4} bending forward, \emph{G5} leaning backward, \emph{G6} walking in place, \emph{G7} looking left and right, and \emph{G8} taking a phone out of a pocket. Across trials we vary the motion speed, the gesture--zone assignment, and each person's position and orientation, from zone centers to zone boundaries and corners.

\noindent\textbf{Simulated Waveforms:}
\label{sec:sim_waveforms}
For every link, we simulate two waveforms, a 77\,GHz FMCW radar and a UWB pulse matching the module above (channel~5, 6.5\,GHz, 500\,MHz bandwidth), each processed into a per-link sequence of complex RDMs (\S.~\ref{sec:distributed_observations}).
A trial lasts 2\,s and yields 20 RDM frames. Every zone of a trial is labeled with its gesture class or, if empty, the no-target-gesture class, and each sample keeps the antenna coordinates, zone definitions, and zone labels.

\subsection{Real-World Data Collection}
\label{sec:real-data}
\label{sec:hw}

\begin{figure*}[t]
    \centering
    \IfFileExists{Text_files/Figures/hw_banner.pdf}{%
        \includegraphics[width=\textwidth]{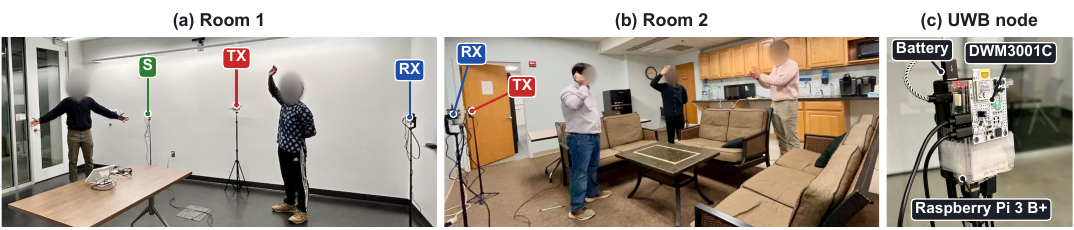}%
    }{\fbox{\parbox[c][3.5cm][c]{0.95\textwidth}{\centering Upload \texttt{hw\_banner.pdf} to Text\_files/Figures}}}
    \Description{Three photographs: Room 1, a sparsely furnished room, with UWB nodes on stands labeled as transmitter, receiver and sync beacon and two people gesturing at the same time; Room 2, a furnished lounge with sofas, a table and a kitchen, with three people gesturing at the same time; and a close-up of one node with its UWB module, Raspberry Pi and battery.}
    \vspace{-0.23in}
    \caption{Our test rooms: (a)~Room~1 ($5.2\times5.35$\,m) and (b)~Room~2 ($5.1\times7.5$\,m, furnished), with people gesturing at once; TX, RX, and $S$ mark nodes on 1.3\,m stands. (c)~A node: Qorvo DWM3001C, Raspberry Pi 3 B+, and battery.}
    \label{fig:hw_banner}
\end{figure*}

\begin{figure}[t]
  \centering
  \IfFileExists{Text_files/Figures/s2r_rooms2d.pdf}{%
    \includegraphics[width=\linewidth]{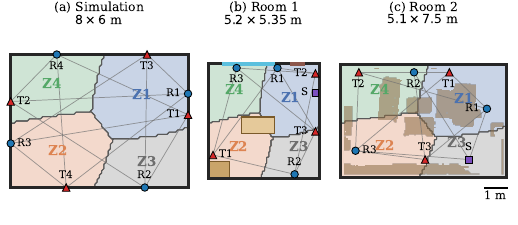}}{%
    \resizebox{\linewidth}{!}{\input{Text_files/Figures/s2r_rooms.tex}}}
  \Description{Top views of three rooms side by side, drawn to scale: the simulated 8 by 6 m room with four transmitters and four receivers; Room 1, 5.2 by 5.35 m, with three transmitters, three receivers, the sync beacon, a table and a box; and Room 2, 5.1 by 7.5 m, with three transmitters, three receivers, the sync beacon and its furniture from a LiDAR scan. Each floor is divided into four colored zones Z1 to Z4, and gray lines connect transmitters and receivers.}
    \vspace{-0.23in}
    \caption{The four-zone tessellation in simulation (a), Room~1 (b), and Room~2 (c). Same-colored tessellated spatial zones correspond; $S$ is the sync beacon.}
  \label{fig:s2r_rooms}
\end{figure}

We implement \wilog with commodity UWB transceivers in two rooms (Fig.~\ref{fig:hw_banner}): a $5.2\times5.35$\,m room with little furniture and nine links, and a $5.1\times7.5$\,m furnished lounge, where furniture constrains the stand positions and the beacon $S$ also transmits, giving twelve links. In both, the node positions come from the placement procedure of \S.~\ref{specitial_zone_device_placement}, and the four zones match those of the four-zone simulation (Fig.~\ref{fig:s2r_rooms}).

\noindent\textbf{Radio Platform:}
\label{sec:hw-boards}
Each node is a Qorvo DWM3001C module (DW3110 transceiver, nRF52833 microcontroller) running our firmware, which schedules transmissions and reads the CIR of every received frame. The seven nodes, $S$, $T_1$--$T_3$, and $R_1$--$R_3$, sit at 1.3\,m with the same antenna orientation and radio settings (Table~\ref{tab:radio}).

\noindent\textbf{Hardware Cost:}
\label{sec:hw-cost}
\wilog uses only commodity hardware. Each node is a Qorvo DWM3001CDK board (about \$30), and each receiver streams its CIRs over USB to a Raspberry Pi~3~B+ (\$35), which stores them. The seven nodes of our deployment cost about \$312 in total.

\begin{table}[t]
  \centering
  \small
  \caption{Radio and capture configuration (IEEE 802.15.4z HRP).}
  \vspace{-0.1in}
  \label{tab:radio}
  \begin{tabular}{@{}ll@{}}
    \toprule
    Parameter & Value \\
    \midrule
    Channel & 5 (6489.6\,MHz center, 499.2\,MHz bandwidth) \\
    PRF / preamble & 64\,MHz, code 9, 128 symbols, PAC 8 \\
    SFD / data rate & 8 symbols, 6.8\,Mb/s \\
    Frame rate & 100 frames/s per link \\
    CIR window & 64 complex taps, 1.0016\,ns spacing \\
    Tap resolution & $\approx$0.30\,m of path length per tap \\
    Doppler range & $\pm$50\,Hz \\
    Nodes & $S$ (beacon), $T_1$--$T_3$, $R_1$--$R_3$ \\
    Links & 9 (Room~1); 12 with $S$ as transmitter (Room~2) \\
    \bottomrule
  \end{tabular}
\end{table}

\begin{figure}[t]
  \centering
  \IfFileExists{Text_files/Figures/sync_cdf.pdf}{%
    \includegraphics[width=\columnwidth]{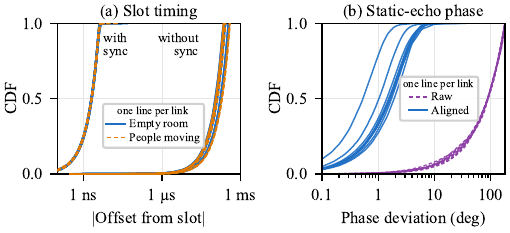}}{%
    \fbox{\parbox[c][3cm][c]{0.9\columnwidth}{\centering\small Upload sync\_cdf.pdf to Text\_files/Figures}}}
  \Description{Two CDF plots with one line per link. Left: offset of transmitter frames from their slots, a few nanoseconds with synchronization and up to a fraction of a millisecond without it, the same with the room empty and with people moving. Right: phase deviation of a static echo, random before alignment and a few degrees after.}
  \vspace{-0.23in}
  \caption{Synchronization and alignment on the nine links of Room~1. (a)~Offset of each transmitter frame from its slot, with and without beacon synchronization. (b)~Phase deviation of the static echo in the empty room, before and after alignment.}
  \label{fig:sync}
\end{figure}

\noindent\textbf{Synchronization:}
\label{sec:hw-sync}
$S$ broadcasts a numbered beacon every 10\,ms, transmitter $T_n$ replies $n\times2.5$\,ms later with the same number, and the receivers pair the frames of all links by number. Transmitter frames arrive within $\pm4$\,ns of their slots (standard deviation 2.3--2.4\,ns per link, the radio's 8\,ns transmit-time rounding), also when people move, and each link delivers 95.7--98.2\% of its frames (Fig.~\ref{fig:sync}(a)). Without the beacon, the transmitters' 1.0--1.7\,ppm clock offsets would push their frames into neighboring slots within about 25\,min.

\noindent\textbf{CIR Capture and Alignment:}
\label{sec:hw-record}
\label{sec:hw-clean}
\label{sec:hw-align}
Each receiver reads a 64-tap CIR window starting 8 taps before the first-path estimate. We align every frame to an empty-room template by correcting its delay to a fraction of a tap and dividing by one complex gain, fitted with robust (Huber) weights so taps changed by a person have little influence; static-echo phase then deviates by a median of 0.5--1.9$^\circ$ per link (Fig.~\ref{fig:sync}(b)).

\noindent\textbf{Recording Protocol:}
Empty-room recordings characterize the static channel and hardware noise. In gesture rounds, one to four people gesture at the same time, each in a different zone, for 5\,s per step, changing zones and gestures across rounds; each round is repeated three times. Nine participants, aged 20 to 40 years and of different heights and builds, took part, and we recorded about 1.7\,h of data in total.

\subsection{Sim-to-Real Transformation}
\label{sec:sim2real}

\begin{figure}[t]
  \centering
  \makebox[\columnwidth][l]{\footnotesize (a)}\\[1pt]
  \begin{tikzpicture}[font=\scriptsize, node distance=2.2mm,
    st/.style={draw, rounded corners=2pt, align=center, text width=1.22cm, minimum height=0.72cm, inner sep=1.5pt, fill=#1},
    st/.default=blue!7,
    src/.style={align=center, text width=1.38cm, font=\tiny, text=black!70, inner sep=1pt},
    >={Stealth[length=1.3mm]}]
    \node[st=black!5] (sim) {Simulated\\ maps};
    \node[st, right=of sim] (sig) {\textbf{Per-link}\\ \textbf{signal}};
    \node[st, right=of sig] (geo) {\textbf{Room and}\\ \textbf{antennas}};
    \node[st, right=of geo] (noi) {\textbf{Noise}\\ \textbf{model}};
    \node[st=green!8, right=of noi] (out) {Real-like\\ training maps};
    \foreach \a/\b in {sim/sig, sig/geo, geo/noi, noi/out} \draw[->] (\a) -- (\b);
    \node[src, below=1.4mm of sim] {$8\times6$\,m, 16 links};
    \node[src, below=1.4mm of sig] (m1) {standing person, pulse shape};
    \node[src, below=1.4mm of geo] (m2) {deployed antennas, zones};
    \node[src, below=1.4mm of noi] (m3) {empty-room recordings};
    \node[src, below=1.4mm of out] {two rooms, 9 or 12 links};
    \foreach \m/\n in {m1/sig, m2/geo, m3/noi} \draw[->, black!55] (\m) -- (\n);
  \end{tikzpicture}\\[2pt]
  \makebox[\columnwidth][l]{\footnotesize (b)}\\[1pt]
  \IfFileExists{Text_files/Figures/noise_steps_strip.pdf}{%
    \includegraphics[width=\columnwidth]{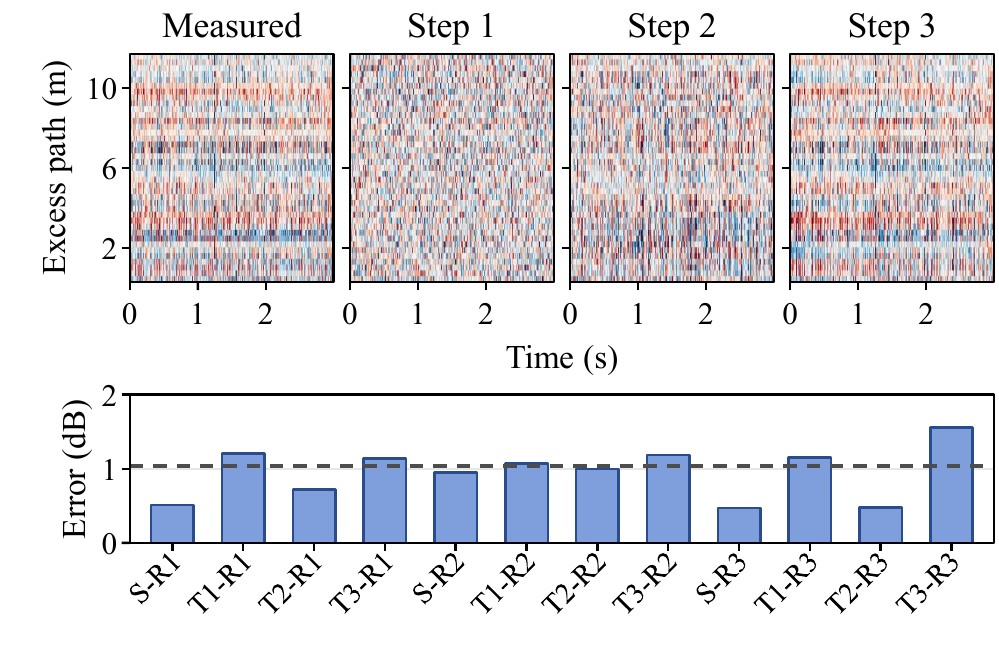}}{%
    \includegraphics[width=\columnwidth]{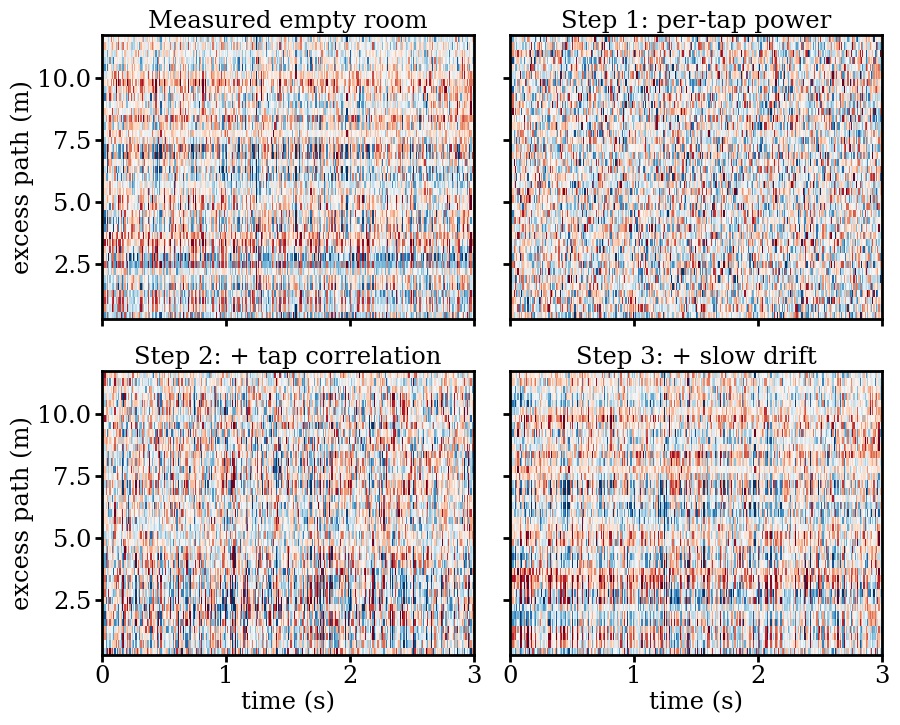}}
  \Description{(a) Flow diagram in one row: simulated maps pass through a per-link signal transformation, a room-shape and antenna-count transformation and a noise model to become real-like training maps; measurements without gestures feed each stage. (b) Raw empty-room frames on one link, measured and after each noise-model step, and the per-link validation error.}
  \vspace{-0.4in}
  \caption{Simulation-to-real transformation. (a)~The stages, with the measurements without gestures that set their parameters. (b)~Noise model on one link: measured and generated empty-room frames (top) and the per-link validation error (bottom).}
  \label{fig:sim2real}
  \label{fig:noise_steps}
  \label{fig:noise_val}
\end{figure}

Simulated and measured maps differ in more than noise. The simulation (\S.~\ref{sec:simulation}) uses an $8\times6$\,m room with 16 links, while our hardware (\S.~\ref{sec:hw-boards}) operates in a $5.2\times5.35$\,m room with nine links and a $5.1\times7.5$\,m room with twelve (Fig.~\ref{fig:s2r_rooms}). The simulated maps also contain no direct path and no noise. We therefore transform every simulated map into the measured domain before training (Fig.~\ref{fig:sim2real}). The transformation is a fixed function of the simulated maps; its parameters come only from measured data without gestures, such as empty rooms and people standing still, so measured gesture recordings remain test data.

\noindent\textbf{Per-Link Signal Transformation:}
\label{sec:s2r-signal}
For link $m$ with transmitter $\mathbf{t}_m$ and receiver $\mathbf{r}_m$, a simulated power map $P^{\mathrm{sim}}_m[r,v]$ over half-path range $r$ and radial velocity $v$ is converted in four steps.
\squishenum
  \item \emph{Static removal.} The zero-velocity bin and its leakage into neighboring bins are removed, as the measured processing removes the mean of each window.
  \item \emph{Level.} The map is scaled so that the person's static return matches measured standing persons (median $-30$\,dB relative to the direct path), so that simulated and measured power share the direct path as reference.
  \item \emph{Range axis.} Half path is mapped to the excess path of the measured CIR taps, $e=2r-d_m$, where $d_m$ is the transmitter--receiver distance, then resampled onto the 0.30\,m taps and convolved with the measured pulse (3\,dB width 2.19\,ns).
  \item \emph{Doppler axis.} Velocity becomes Doppler at the UWB carrier, $f=2v/\lambda$ with $\lambda=4.62$\,cm, folded into the measured $\pm50$\,Hz window as aliasing does at 100 frames/s.
\squishend

\noindent\textbf{Room Shape and Antenna Count:}
\label{sec:s2r-geometry}
Because the two rooms differ in size, zone layout, and number of links (Fig.~\ref{fig:s2r_rooms}), the model must not depend on link identity or absolute coordinates. For each zone $\mathcal{Z}_k$ and link $(t_i,r_j)$ of the \emph{target} deployment, the range bins are recomputed from the target geometry (\S.~\ref{sec:distributed_observations}), and the link weights $w^{k}_{i,j}$ are re-initialized as in \S.~\ref{neural_fusion}, from each link's bistatic Doppler sensitivity (Eq.~\eqref{eq:bistatic_doppler}) to motion from the zone center toward the room center.
 Normalizing over the available links keeps one $T\times N_d$ image per zone of the same scale, whether there are 16 links (simulation), nine (Room~1), or twelve (Room~2); links that lose frames in a window are dropped before normalizing. Per-link parameters are therefore never transferred by link index; they are re-derived from the target geometry.

\noindent\textbf{Noise Modeling:}
\label{sec:s2r-noise}
Measured maps have receiver noise and clutter fluctuations that the simulation lacks. We model them from empty-room recordings: for each link, we subtract the static mean of the aligned CIR frames (\S.~\ref{sec:hw-align}) and build a generative model of the residual over the 40 taps used for maps in three steps (Fig.~\ref{fig:noise_steps}):
\squishenum
  \item \emph{Per-tap power.} Each tap receives complex Gaussian noise with its measured power.
  \item \emph{Tap correlation.} The taps are drawn jointly from the measured $80\times80$ covariance of their real and imaginary parts through its Cholesky factor; neighboring taps share about half of their fluctuation ($|r|\approx0.55$).
  \item \emph{Slow drift per tap.} The residual is split into a slow and a fast part, each with its own tap covariance, and the slow part follows the measured slow-time spectrum.
\squishend  
Generated frames pass through the same map processing as measured data.

On an empty-room session  (Fig.~\ref{fig:noise_val}), generated and measured maps agree to a median error of 1.04\,dB per map cell, within 1.4\,dB on 11 of the 12 links and within 1.6\,dB on all of them. 
We pre-generate a bank of 6{,}000 noise maps during training.

\subsection{Training and Test Protocol}
\label{sec:training}

A training example is a synchronized multi-link window, a zone, and that zone's gesture label, so each scene window yields one example per zone. The device and zone geometry fix each zone's range bins, and the scenario metadata (\S.~\ref{sec:simulation}) supplies the labels; the person's coordinates are never an input. The beamformers and the classifier are trained jointly with the cross-entropy loss over the labeled window--zone pairs, with class weights if the data are imbalanced. Hyperparameters are chosen on validation data, and the partitions are fixed before overlapping windows are extracted, so all windows of a recording stay in one partition.

To prevent a fixed gesture--zone association, the data vary both the gestures and their zones. For each simulated layout (four and eight zones, \S.~\ref{sec:sim_design}), separate training and test sets evaluate generalization to (i) unseen positions within a zone; (ii) unseen gesture--zone assignments, e.g., training on $(\mathcal{Z}_1,G_1)$ and $(\mathcal{Z}_2,G_2)$ and testing on $(\mathcal{Z}_1,G_2)$ and $(\mathcal{Z}_2,G_3)$; (iii) the same gesture in a different zone; (iv) one or more empty zones at test time, with all zones occupied in training; and (v) the same gesture in several zones versus different gestures across zones.

\noindent\textbf{Temporal Windows:}
A trial can supply several network inputs; e.g., a 2\,s simulated trial of 20 RDM frames yields multiple 10-frame windows. The window length, stride, and frame interval set the observation duration, update rate, and overlap between predictions; we report them separately and count overlapping windows of a recording as one trial.

\subsection{Zero-Day Deployment and Inference}
\label{sec:inference}
In zero-day deployment, the model trained on transformed simulated data (\S.~\ref{sec:sim2real}) runs directly on measurements from the deployed system, before any fine-tuning on labeled real gestures. The measurements are aligned to the empty-room template (\S.~\ref{sec:hw-align}), and the device positions and zones (\S.~\ref{specitial_zone_device_placement}) determine the range bins $\mathcal{N}^{k}_{i,j}$. For each window of the continuous stream, we extract the zone-specific RDM sequences from all links, beamform them per zone, and classify all $K$ zones in one batch. For trial-level evaluation, we average the window logits of each zone before assigning the label; any voting or smoothing is part of the pipeline and counted in latency and accuracy.

\subsection{Few-Shot and Continual Fine-Tuning}
\label{sec:fewshot}
\label{sec:adaptation}

After zero-day deployment, \wilog is fine-tuned with a few labeled trials per gesture. We jointly update the beamformer and the CNN with the cross-entropy loss, masking classes that exist only in simulation, for 15 epochs at a learning rate of $10^{-4}$, which limits drift from the initially learned features. Each window is mirrored along the Doppler axis with probability 0.5, since the Doppler sign flips with the user's facing direction and a few trials may not cover both. For the smallest budgets, we also fit a randomized tree ensemble on log-Doppler profiles averaged over each link's zone range bins and folded over the velocity sign, and select per budget the learner with the higher validation accuracy.

During operation, new labeled sessions may arrive from other participants or on other days, and the network must learn them without forgetting earlier sessions or storing all past data. For each new session, it starts from the previous model and trains on the new data together with a small class-balanced replay memory, distilling its outputs on the replayed windows toward those of the frozen previous model at temperature $\tau=2$. Afterwards, 30 windows per class from the new session join the memory (about 90 per session for three gestures). Replay keeps real labeled examples of earlier sessions in every batch, and distillation preserves the previous decisions on them.

\section{Evaluation}
\label{sec:sim_eval}

We evaluate \wilog through simulated and real-world experiments, using simulated radar observations and real-world data collected with a UWB radar, to assess its performance in tessellation zone-specific gesture recognition across different spatial-zone configurations.

\subsection{Simulation-Based Experiments}

\begin{figure}[h]
    \centering
    \includegraphics[width=\linewidth]{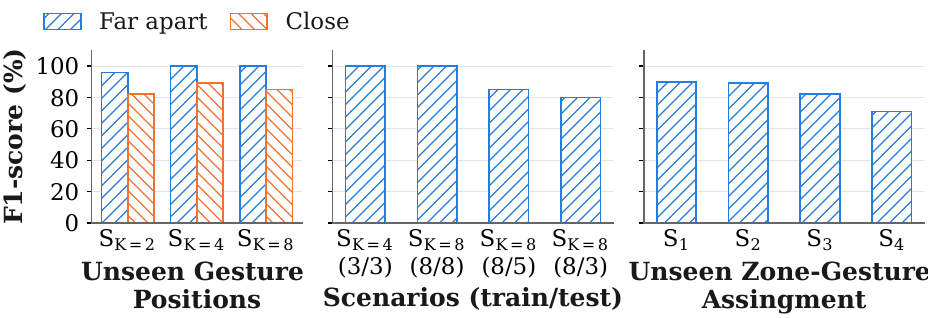}
    \vspace{-0.2in}
    \caption{Left to right: (a) F1-score of \wilog with unseen gesture positions, when people are far apart and close. (b) F1-score for a tessellation into \(K=8\) tessellated spatial zones. The scenarios $P/K$ are defined, trained with $K$ persons present in each tessellated zone, and tested with only $P$ persons. (c) Performance of \wilog in unseen gesture and tessellated zone assignment.}
    \label{fig:end_to_end_simulation}
\end{figure}

\noindent\textbf{Unseen Positions and Tessellation:}
We evaluate \wilog's ability to generalize to unseen positions within each tessellated zone. During training and testing, participants perform the same gestures at different positions within their assigned zones. \wilog achieves F1-scores of $100\%$, $100\%$, and $96\%$ (Fig.~\ref{fig:end_to_end_simulation}a) for $\mathcal{S}_{K=2}$, $\mathcal{S}_{K=4}$, and $\mathcal{S}_{K=8}$, respectively, where $K$ defines the number of the zones.These results demonstrate that \wilog maintains high recognition performance across different participant positions within a zone. This is supported by optimized transmitter-receiver placement and zone-specific range slicing and Doppler-aware multi-perspective fusion, which improve gesture observability and isolate gesture-related signals from surrounding zones.

Next, we evaluate \wilog's robustness to spatial ambiguity by considering gestures performed near zone boundaries, where gesture locations are separated by at most $2$ range bins. This increases the overlap between zone-specific reflections, making gesture recognition more challenging. As shown in Fig.~\ref{fig:end_to_end_simulation}a, \wilog achieves F1-scores of $89\%$, $85\%$, and $82\%$ for $\mathcal{S}_{K=2}$, $\mathcal{S}_{K=4}$, and $\mathcal{S}_{K=8}$, respectively. These results demonstrate that \wilog maintains high recognition performance even under increased spatial ambiguity near zone boundaries.

\noindent\textbf{Robustness to Occupancy and Zone Assignment:} We first test robustness to the number of people present (Fig.~\ref{fig:end_to_end_simulation}b). We consider four settings: training and testing with three people ($\mathcal{S}_{3/3}$), and training with eight people followed by testing with eight, five, or three ($\mathcal{S}_{8/8}$, $\mathcal{S}_{8/5}$, and $\mathcal{S}_{8/3}$). When the number of people is the same in training and testing, \wilog reaches an F1-score of 100\%. When fewer people are present at test time, it still reaches 85\% with five and 80\% with three, so it recognizes gestures even when several zones become empty.

We then test whether \wilog recognizes gestures when their zone assignments change between training and testing (Fig.~\ref{fig:end_to_end_simulation}c). In $\mathcal{S}_1$, occupied and empty zones swap, so gestures are performed in previously empty zones; in $\mathcal{S}_2$, gesture assignments vary across all four zones; in $\mathcal{S}_3$, one zone sees different gestures in testing while the other stays empty; and in $\mathcal{S}_4$, two zones exchange their gestures. \wilog reaches F1-scores of 90\%, 89\%, 82\%, and 70\% for $\mathcal{S}_1$--$\mathcal{S}_4$, respectively. $\mathcal{S}_4$ is the hardest case, since each zone is tested on gestures it never saw in training, yet \wilog still reaches 70\%, showing that it generalizes to unseen gesture--zone assignments.

\subsection{Real World Experiments}
\label{sec:evaluation}
In this section, we present the real-world evaluations.

\begin{figure}[h]
    \centering
    \includegraphics[width=\linewidth]{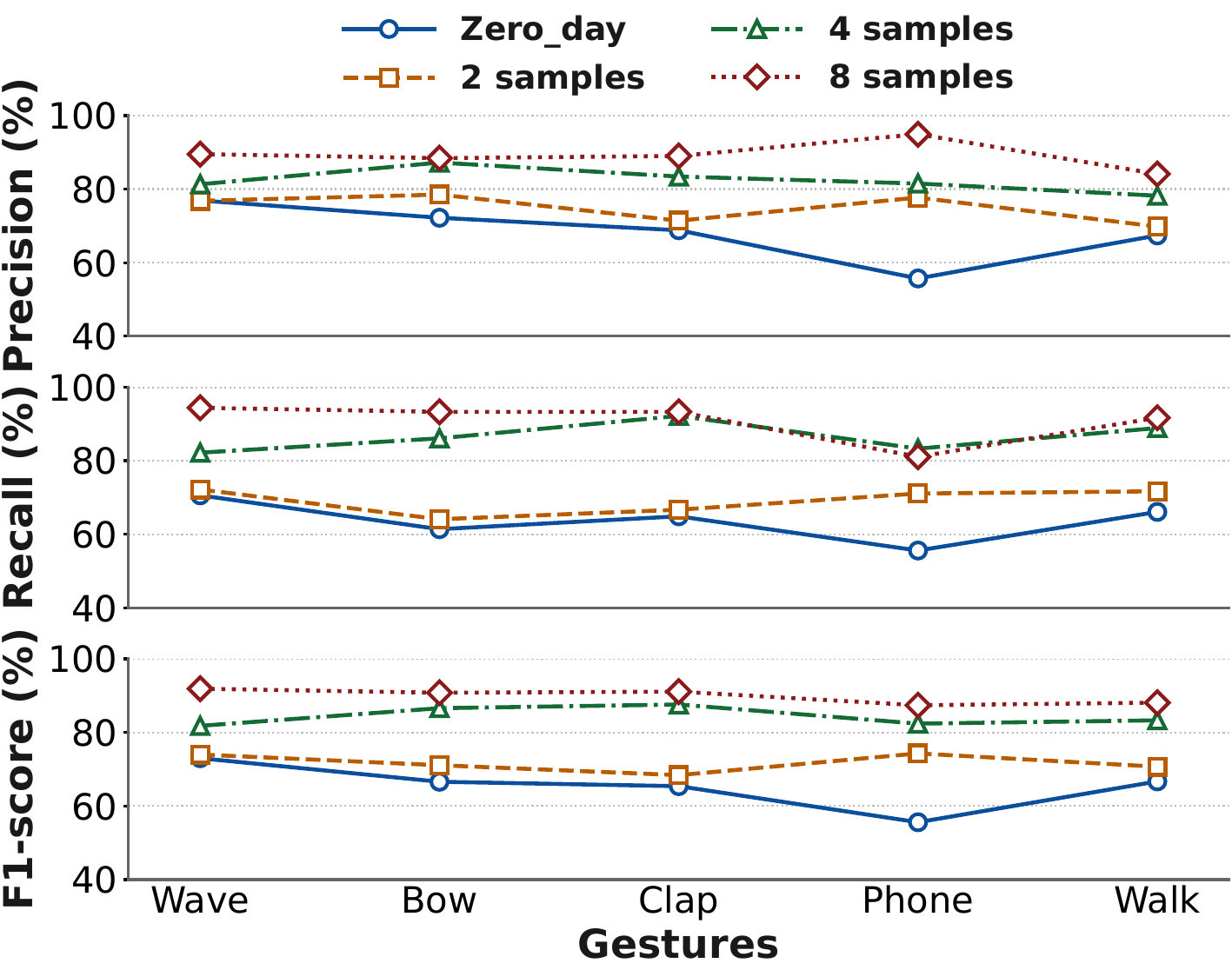}
    \vspace{-0.2in}
    \caption{Per-zone gesture precision, recall, and F1-score of end-to-end \wilog across the tessellated spatial zones in a new deployment, without fine-tuning (zero-day) and after few-shot fine-tuning with 2, 4, and 8 labeled samples per gesture.}
    \label{fig:end_to_end}
\end{figure}

\begin{figure*}[t]
    \centering
    \begin{subfigure}[b]{0.27\textwidth}
        \includegraphics[width=\linewidth]{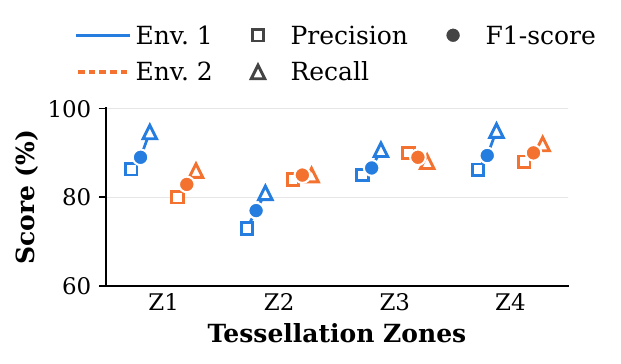}
        \caption{}\label{fig:zone_wise_recognition}
    \end{subfigure}\hfill
    \begin{subfigure}[b]{0.325\textwidth}
        \includegraphics[width=\linewidth]{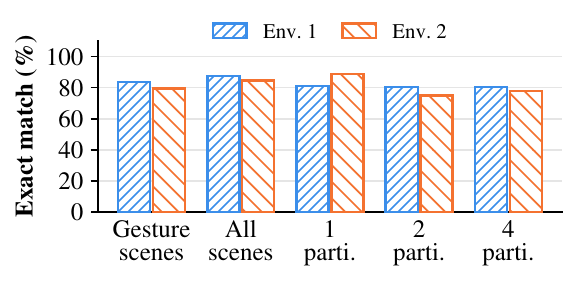}
        \caption{}\label{fig:exact_match}
    \end{subfigure}\hfill
    \begin{subfigure}[b]{0.38\textwidth}
        \includegraphics[width=\linewidth]{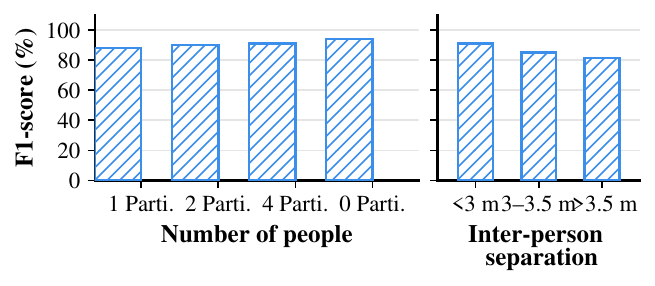}
        \caption{}\label{zone_by_zone}
    \end{subfigure}
    \vspace{-0.13in}
    \caption{Real-world recognition in Environments~1 and~2. (a)~Per-zone precision, recall, and F1-score. (b)~Scene-level exact match -- a scene is correct only if every tessellated spatial zone is predicted correctly; gesture scenes contain at least one gesture, scenes include idle and empty zones, and 1, 2, or 4 participants gesture at once. (c)~F1-score versus the number of people gesturing at once (left) and the distance between the centers of the two active zones (right).}
    \label{fig:real_rowA}
\end{figure*}

\noindent\textbf{End-to-End Recognition:}
\wilog is trained on simulation and retrained on transformed simulation (\S.~\ref{sec:sim2real}). We test it \emph{zero-day}, without labeled real gesture data, and after few-shot fine-tuning with 2, 4, and 8 labeled samples per gesture (Fig.~\ref{fig:end_to_end}). 

\noindent\textbf{Zero-Day Recognition:} Without labeled real samples, \wilog reaches a mean F1-score of about 71\%: the representations learned from transformed simulation transfer to real measurements, so the simulation-to-real transformation bridges much of the gap between the two.

\noindent\textbf{Few-Shot Gesture Recognition:} The F1-score rises with the number of labeled real samples (Fig.~\ref{fig:end_to_end}): about 75\% with 2 samples, above 80\% for all gestures with 4, and about 91\% with 8, so a few labeled samples per gesture suffice for reliable recognition.

\noindent\textbf{ Tessellation Zone-wise Performance:} Fig.~\ref{fig:zone_wise_recognition} shows gesture recognition performance across the four zones in two environments with room dimensions of $5.2\,m\times5.35\,m$ and $5.1\,m\times 7.5\,m$. In Environment~1, \wilog achieves an F1-score of up to $89\%$, with $90\%$ precision and $86\%$ recall across the four zones. Similarly, in Environment~2, \wilog achieves an F1-score of $90\%$, with $89\%$ precision and $91\%$ recall. These results demonstrate consistent gesture recognition performance across different zones and deployment environments.

\begin{table*}[t]
    \centering
    \footnotesize
    \setlength{\tabcolsep}{3.5pt}
    \caption{Comparison with prior RF systems for multi-person gesture and activity recognition. \cmark{}~supported; \pmark{}~partly (see text); \xmark{}~not supported.}
    \vspace{-0.15in}
    \label{tab:comparison}
    \begin{tabular}{@{}llcccllc@{}}
    \toprule
    Work & Sensing & \begin{tabular}[b]{@{}c@{}}Multi-\\person\end{tabular} & \begin{tabular}[b]{@{}c@{}}Multi-person\\+ location\end{tabular} & Occlusion & Reported result & \begin{tabular}[b]{@{}c@{}}Training\\data\end{tabular} & \begin{tabular}[b]{@{}c@{}}Real labels\\needed\end{tabular}\\
    \midrule
    MUSE-Fi~\cite{hu2023musefi} & Wi-Fi AP + phone per person & \cmark & \xmark & \cmark & $>$98\% (gesture detection) & real & full\\
    MARS~\cite{sen2024mars} & mmWave, 1 radar & \cmark & \cmark & \pmark & $>$93\% (19 activities) & real & full\\
    Han et al.~\cite{han2025robust} & mmWave, 1 radar & \cmark & \cmark & \xmark & 92.80\% (5 gestures) & real & full\\
    SeRadar~\cite{gong2025seradar} & mmWave, 1 radar & \pmark & \pmark & \cmark & 92.43\% (6 gestures) & real & full\\
    Song et al.~\cite{song2026multitarget} & UWB MIMO radar & \cmark & \cmark & \cmark & 95.33\% (multi-target) & real & full\\
    \midrule
    \textbf{\wilog} & distr.\ UWB, 3\,Tx$\times$3\,Rx & \cmark & \cmark & \cmark & F1 71\% (0-shot) / 91\% (8-shot) & sim.\ + transform & 0 / 2--8 per gesture\\
    \bottomrule
    \end{tabular}
\end{table*}

\noindent\textbf{Exact Scene Match:} A scene counts as correct only if the gestures in all four zones are predicted correctly (Fig.~\ref{fig:exact_match}). In Environment~1, \wilog matches 87.5\% of all scenes, including those with idle participants or empty zones, and 83.5\% of scenes with at least one gesture; in Environment~2, it matches 84\% and 79.3\%, respectively. In both environments, the exact-match accuracy stays nearly constant as the number of people gesturing at once grows from two to four. These results demonstrate that \wilog can effectively recognize concurrent gestures across neighboring zones. This is enabled by zone-specific range slicing and per-zone beamforming, which isolate the observations from each zone, even when all four zones are active.

\noindent\textbf{Effect of the Number of People:} We evaluate the effect of the number of participants performing gestures simultaneously shown in Fig.~\ref{zone_by_zone}, left. In the one-participant setting, a single participant performs gestures in each of the four zones in turn, while the remaining zones stay empty. In the two- and four-participant settings, two and four participants perform gestures simultaneously in different zones, respectively. We also consider an empty-room setting, where all zones are classified as no-gesture. \wilog achieves F1-scores of $88\%$, $90\%$, and $91\%$ with one, two, and four participants, respectively, and $94\%$ in the empty-room setting. These results demonstrate that \wilog maintains consistent tessellated zone-specific gesture recognition performance across different numbers of participants occupying the zones.

\noindent\textbf{Effect of Inter-Person Separation:} The F1-score is 91\% when two participants are less than 3\,m apart, and 85\% and 81\% at 3--3.5\,m and beyond 3.5\,m (Fig.~\ref{zone_by_zone}, right), so \wilog recognizes concurrent gestures reliably even for nearby participants.

\begin{figure}[h]
    \centering
    \includegraphics[width=0.85\linewidth]{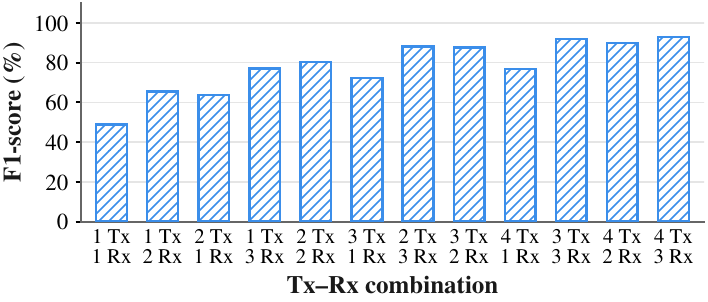}
    \vspace{-0.2in}
    \caption{F1-score for every combination of $N_T$ transmitters and $N_R$ receivers.}
    \label{fig:tx_rx_combination}
\end{figure}

\noindent\textbf{Number of Transmitters and Receivers:} We vary the number of transmitters ($N_T$) and receivers ($N_R$) in Room~1 (Fig.~\ref{fig:hw_banner}a) and report every combination in Fig.~\ref{fig:tx_rx_combination}. The F1-score rises with the number of links, with diminishing returns: from 49\% with a single link to 88\% with six links, 91\% with nine, and 92\% with all twelve. Three transmitters and three receivers placed by our optimization therefore suffice to separate the four zones in this room, although the number needed depends on room size and geometry. For a fixed number of links, splitting devices between both roles helps: with four links, 2\,Tx and 2\,Rx reach 81\% versus 77\% for 4\,Tx and 1\,Rx, since more distinct transmitter--receiver pairs give more diverse bistatic paths through each zone.

Overall, these results demonstrate that the number and allocation of transmitters and receivers affect gesture recognition performance. For Room~1, 3\,Tx and 3\,Rx provide a good trade-off between recognition performance and processing overhead, achieving an F1-score of $91\%$.

\noindent\textbf{Comparison with Prior Systems:}
\label{sec:comparison}
Table~\ref{tab:comparison} compares \wilog with recent RF systems for multi-person gesture and activity recognition. They separate concurrent users through a phone carried by each person~\cite{hu2023musefi}, a single mmWave radar~\cite{sen2024mars,han2025robust}, or a UWB MIMO array~\cite{song2026multitarget}, and SeRadar recovers occluded targets from secondary reflections~\cite{gong2025seradar}. All of them, however, observe the scene from one vantage point or a carried device, and all are trained on fully labeled data collected in the deployment. \wilog observes every zone from distributed transmitters and receivers and learns almost entirely from simulation: it reaches an F1-score of 71\% without labeled real data and 91\% with eight labeled samples per gesture, close to the 92--96\% that prior systems report with fully labeled real datasets.
\begin{figure}[h]
    \centering
    \includegraphics[width=\linewidth]{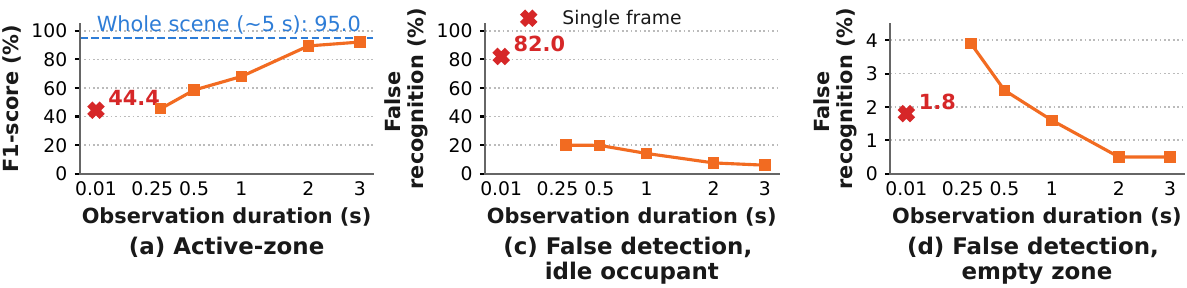}
    \vspace{-0.2in}
    \caption{F1-score in active zones and false-recognition rate in idle-occupied and empty zones versus observation window.}
    \label{fig:combine_temporal}
\end{figure}

\noindent\textbf{Effect of Observation Duration:} We vary the observation window from a single frame (10\,ms) to 3\,s (Fig.~\ref{fig:combine_temporal}). In active zones, the F1-score rises from 44\% for a single frame to 89\% at 2\,s and 92\% at 3\,s, and averaging over a whole 5\,s scene reaches 95\%, since gestures such as bowing, walking in place, and taking out a phone unfold over one to two seconds. In idle-occupied zones, breathing and postural sway raise the noise floor below 0.8\,Hz by 14.4\,dB, so 82\% of single frames are falsely recognized as gestures; a 2\,s window lowers this to 8\% (6\% at 3\,s). Empty zones stay below 4\% at every duration and reach 0.5\% from 2\,s, as zone-specific range slicing keeps out motion from neighboring zones. Windows of about 2\,s therefore capture most of the benefit.

\subsection{Ablation Study}
\begin{figure}
    \centering
    \includegraphics[width=0.85\linewidth]{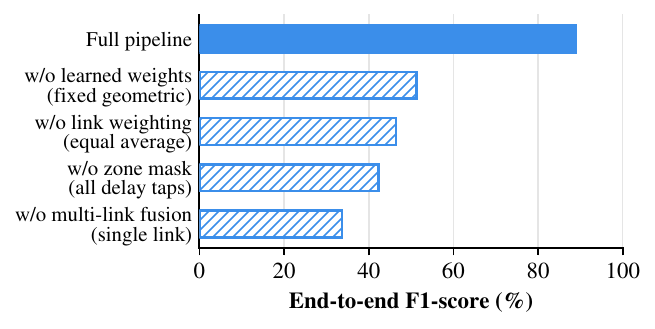}
    \vspace{-0.2in}
    \caption{Ablation of \wilog: end-to-end F1-score of the full pipeline (solid) compared against one component removed at a time (hatched).}
    \label{fig:ablation}
\end{figure}

We evaluate the contribution of each component of \wilog by removing one component at a time or replacing it with a simpler alternative (Fig.~\ref{fig:ablation}). The complete pipeline achieves an F1-score of 91\%. 

\noindent\textbf{Multi-Link Fusion:} Replacing multi-link fusion with a single link reduces the F1-score to 33.7\% ($-52.4$), representing the largest performance drop. A single bistatic link captures only one path length and one Doppler direction, making it difficult to distinguish zones with similar ranges and capture gestures performed in different directions. Combining links with different bistatic directions provides spatial diversity and captures complementary gesture information.

\noindent\textbf{Tessellated Spatial Zone Mask:} Using all range bins instead of the range bins associated with each zone reduces the F1-score to 42.3\% ($-43.8$). Without zone-specific range masking, the observations also contain reflections from participants in neighboring zones. Consequently, concurrent gestures mix in the fused maps, making it difficult to associate each gesture with its corresponding zone. This highlights the importance of restricting the input to the precomputed range bins of each zone.

\noindent\textbf{Learned Link Weighting:} Assigning equal weights to all links reduces the F1-score to 46.4\% ($-39.7$). This is because different links provide different levels of sensitivity to gestures depending on the positions of the zones, transmitters, and receivers. Equal weighting does not account for these differences and reduces the contribution of more informative links.

\noindent\textbf{Learned Weights:} Using the geometric initialization instead of learned weights reduces the F1-score to 51.3\% ($-34.8$). Learning the weights using gesture labels allows \wilog to adapt the link contributions to these variations and improve recognition performance.

\section{Discussion and Limitations}
\label{sec:discussion}

\noindent\textbf{Adaptation to Real-World Links:} Although \wilog is trained only on transformed simulation, it still needs a few labeled real-world trials per gesture to reach high accuracy (\S.~\ref{sec:adaptation}). We also explored several online test-time adaptation (OTTA) strategies, which update the model on unlabeled measured windows during operation. Their benefit is currently limited by how the measured links are encoded: real links differ from simulated ones in multipath, noise, and human motion in ways that the transformation of \S.~\ref{sec:sim2real} does not fully capture. Designing a link encoding and a generalization model for real-world links, so that \wilog can adapt without any labeled real data, is the focus of our ongoing work.

\noindent\textbf{Device Placement, Zone Size, and Synchronization:} The placement of the devices determines the zones (\S.~\ref{specitial_zone_device_placement}). In many deployments, doors, windows, furniture, or power access prevent the optimized distribution. Separating the same locations then requires more links, which increases the load on the processing pipeline, since every link contributes one range--Doppler sequence to each zone. Zone size is bounded in the same way: smaller zones require either more links observing each location from different directions or a finer range resolution. Synchronization adds a further constraint, because every transmitter must reliably hear the beacon. A beacon in line of sight of all transmitters, or a wired clock, removes this limitation.

\noindent\textbf{Bandwidth and Interference:} With 500\,MHz of bandwidth, our radios resolve about 0.30\,m of path length (Table~\ref{tab:radio}), which limits how close two gestures can be and still be told apart. Higher-bandwidth radars, such as the 60--64\,GHz TI IWR6843 with 4\,GHz of bandwidth~\cite{ti_iwr6843} or Soli with 7\,GHz at 60\,GHz~\cite{lien2016soli}, resolve a few centimeters. They could separate even fine, closely spaced gestures. Large reflectors near the people also affect \wilog: a person who deliberately carries several sizable metal objects can dominate the returns of their zone and of zones sharing the same range bins, which lowers accuracy.

\section{Conclusion}
\label{sec:conclusion}

We presented \wilog, a distributed UWB radar system that recognizes the simultaneous gestures of multiple people and assigns each gesture to its zone. It combines zone-defining device placement, zone-specific range--Doppler maps, and a Doppler-aware neural beamformer, and is trained on HFSS simulation transferred to real hardware without gesture data. It reaches F1-scores of 96--100\% at unseen positions in simulation and about 91\% in the real world.

\newpage
\bibliographystyle{ACM-Reference-Format}
\bibliography{WiMLoGeR_Resource3/Resource3/references}


\begin{thebibliography}{45}


\ifx \showCODEN    \undefined \def \showCODEN     #1{\unskip}     \fi
\ifx \showDOI      \undefined \def \showDOI       #1{#1}\fi
\ifx \showISBNx    \undefined \def \showISBNx     #1{\unskip}     \fi
\ifx \showISBNxiii \undefined \def \showISBNxiii  #1{\unskip}     \fi
\ifx \showISSN     \undefined \def \showISSN      #1{\unskip}     \fi
\ifx \showLCCN     \undefined \def \showLCCN      #1{\unskip}     \fi
\ifx \shownote     \undefined \def \shownote      #1{#1}          \fi
\ifx \showarticletitle \undefined \def \showarticletitle #1{#1}   \fi
\ifx \showURL      \undefined \def \showURL       {\relax}        \fi
\providecommand\bibfield[2]{#2}
\providecommand\bibinfo[2]{#2}
\providecommand\natexlab[1]{#1}
\providecommand\showeprint[2][]{arXiv:#2}

\bibitem[Ahmed et~al\mbox{.}(2022)]%
        {ahmed2022radar}
\bibfield{author}{\bibinfo{person}{Shahzad Ahmed}, \bibinfo{person}{Wancheol Kim}, \bibinfo{person}{Junbyung Park}, {and} \bibinfo{person}{Sung~Ho Cho}.} \bibinfo{year}{2022}\natexlab{}.
\newblock \showarticletitle{Radar based air-writing gesture recognition using a novel multi-stream CNN approach}.
\newblock \bibinfo{journal}{\emph{IEEE Internet of Things Journal}} \bibinfo{volume}{9}, \bibinfo{number}{23} (\bibinfo{year}{2022}), \bibinfo{pages}{23869--23880}.
\newblock


\bibitem[Bocca et~al\mbox{.}(2014)]%
        {bocca2014multiple}
\bibfield{author}{\bibinfo{person}{Maurizio Bocca}, \bibinfo{person}{Ossi Kaltiokallio}, \bibinfo{person}{Neal Patwari}, {and} \bibinfo{person}{Suresh Venkatasubramanian}.} \bibinfo{year}{2014}\natexlab{}.
\newblock \showarticletitle{Multiple Target Tracking with {RF} Sensor Networks}.
\newblock \bibinfo{journal}{\emph{IEEE Transactions on Mobile Computing}} \bibinfo{volume}{13}, \bibinfo{number}{8} (\bibinfo{year}{2014}), \bibinfo{pages}{1787--1800}.
\newblock
\urldef\tempurl%
\url{https://doi.org/10.1109/TMC.2013.92}
\showDOI{\tempurl}


\bibitem[Canil et~al\mbox{.}(2023)]%
        {canil2023oracle}
\bibfield{author}{\bibinfo{person}{Marco Canil}, \bibinfo{person}{Jacopo Pegoraro}, \bibinfo{person}{Anish Shastri}, \bibinfo{person}{Paolo Casari}, {and} \bibinfo{person}{Michele Rossi}.} \bibinfo{year}{2023}\natexlab{}.
\newblock \showarticletitle{ORACLE: Occlusion-resilient and self-calibrating mmWave radar network for people tracking}.
\newblock \bibinfo{journal}{\emph{IEEE Sensors Journal}} \bibinfo{volume}{24}, \bibinfo{number}{3} (\bibinfo{year}{2023}), \bibinfo{pages}{3157--3171}.
\newblock


\bibitem[Canil et~al\mbox{.}(2024)]%
        {canil2024oracle}
\bibfield{author}{\bibinfo{person}{Marco Canil}, \bibinfo{person}{Jacopo Pegoraro}, \bibinfo{person}{Anish Shastri}, \bibinfo{person}{Paolo Casari}, {and} \bibinfo{person}{Michele Rossi}.} \bibinfo{year}{2024}\natexlab{}.
\newblock \showarticletitle{{ORACLE}: Occlusion-Resilient and Self-Calibrating {mmWave} Radar Network for People Tracking}.
\newblock \bibinfo{journal}{\emph{IEEE Sensors Journal}} \bibinfo{volume}{24}, \bibinfo{number}{3} (\bibinfo{year}{2024}), \bibinfo{pages}{3157--3171}.
\newblock
\urldef\tempurl%
\url{https://doi.org/10.1109/JSEN.2023.3339369}
\showDOI{\tempurl}


\bibitem[Chen et~al\mbox{.}(2024)]%
        {chen2024roadside}
\bibfield{author}{\bibinfo{person}{Jian-Kai Chen}, \bibinfo{person}{Ming-Chun Lee}, \bibinfo{person}{Po-Chun Kang}, {and} \bibinfo{person}{Ta-Sung Lee}.} \bibinfo{year}{2024}\natexlab{}.
\newblock \showarticletitle{Roadside radar network deployment and parameter optimization in road environments}.
\newblock \bibinfo{journal}{\emph{IEEE Transactions on Vehicular Technology}} \bibinfo{volume}{73}, \bibinfo{number}{8} (\bibinfo{year}{2024}), \bibinfo{pages}{11878--11894}.
\newblock


\bibitem[Chen et~al\mbox{.}(2023)]%
        {chen2023environment}
\bibfield{author}{\bibinfo{person}{Weiyan Chen}, \bibinfo{person}{Hongliu Yang}, \bibinfo{person}{Xiaoyang Bi}, \bibinfo{person}{Rong Zheng}, \bibinfo{person}{Fusang Zhang}, \bibinfo{person}{Peng Bao}, \bibinfo{person}{Zhaoxin Chang}, \bibinfo{person}{Xujun Ma}, {and} \bibinfo{person}{Daqing Zhang}.} \bibinfo{year}{2023}\natexlab{}.
\newblock \showarticletitle{Environment-aware multi-person tracking in indoor environments with mmWave radars}.
\newblock \bibinfo{journal}{\emph{Proceedings of the ACM on Interactive, Mobile, Wearable and Ubiquitous Technologies}} \bibinfo{volume}{7}, \bibinfo{number}{3} (\bibinfo{year}{2023}), \bibinfo{pages}{1--29}.
\newblock


\bibitem[Chen and Zhang(2023)]%
        {chen2023rfgenesis}
\bibfield{author}{\bibinfo{person}{Xingyu Chen} {and} \bibinfo{person}{Xinyu Zhang}.} \bibinfo{year}{2023}\natexlab{}.
\newblock \showarticletitle{{RF Genesis}: Zero-Shot Generalization of {mmWave} Sensing through Simulation-Based Data Synthesis and Generative Diffusion Models}. In \bibinfo{booktitle}{\emph{Proceedings of the 21st ACM Conference on Embedded Networked Sensor Systems (SenSys)}}. \bibinfo{publisher}{ACM}, \bibinfo{address}{New York, NY, USA}, \bibinfo{pages}{28--42}.
\newblock
\urldef\tempurl%
\url{https://doi.org/10.1145/3625687.3625798}
\showDOI{\tempurl}


\bibitem[Chi et~al\mbox{.}(2024)]%
        {chi2024rfdiffusion}
\bibfield{author}{\bibinfo{person}{Guoxuan Chi}, \bibinfo{person}{Zheng Yang}, \bibinfo{person}{Chenshu Wu}, \bibinfo{person}{Jingao Xu}, \bibinfo{person}{Yuchong Gao}, \bibinfo{person}{Yunhao Liu}, {and} \bibinfo{person}{Tony~Xiao Han}.} \bibinfo{year}{2024}\natexlab{}.
\newblock \showarticletitle{{RF-Diffusion}: Radio Signal Generation via Time-Frequency Diffusion}. In \bibinfo{booktitle}{\emph{Proceedings of the 30th Annual International Conference on Mobile Computing and Networking (MobiCom)}}. \bibinfo{publisher}{ACM}, \bibinfo{address}{New York, NY, USA}, \bibinfo{numpages}{16}~pages.
\newblock
\urldef\tempurl%
\url{https://doi.org/10.1145/3636534.3649348}
\showDOI{\tempurl}


\bibitem[Ding et~al\mbox{.}(2020)]%
        {ding2020rfnet}
\bibfield{author}{\bibinfo{person}{Shuya Ding}, \bibinfo{person}{Zhe Chen}, \bibinfo{person}{Tianyue Zheng}, {and} \bibinfo{person}{Jun Luo}.} \bibinfo{year}{2020}\natexlab{}.
\newblock \showarticletitle{{RF-Net}: A Unified Meta-Learning Framework for {RF}-enabled One-Shot Human Activity Recognition}. In \bibinfo{booktitle}{\emph{Proceedings of the 18th ACM Conference on Embedded Networked Sensor Systems (SenSys)}}. \bibinfo{publisher}{ACM}, \bibinfo{address}{New York, NY, USA}, \bibinfo{pages}{517--530}.
\newblock
\urldef\tempurl%
\url{https://doi.org/10.1145/3384419.3430735}
\showDOI{\tempurl}


\bibitem[Gao et~al\mbox{.}(2022)]%
        {gao2022robust}
\bibfield{author}{\bibinfo{person}{Ruiyang Gao}, \bibinfo{person}{Wenwei Li}, \bibinfo{person}{Yaxiong Xie}, \bibinfo{person}{Enze Yi}, \bibinfo{person}{Leye Wang}, \bibinfo{person}{Dan Wu}, {and} \bibinfo{person}{Daqing Zhang}.} \bibinfo{year}{2022}\natexlab{}.
\newblock \showarticletitle{Towards Robust Gesture Recognition by Characterizing the Sensing Quality of {WiFi} Signals}.
\newblock \bibinfo{journal}{\emph{Proceedings of the ACM on Interactive, Mobile, Wearable and Ubiquitous Technologies}} \bibinfo{volume}{6}, \bibinfo{number}{1} (\bibinfo{year}{2022}).
\newblock
\urldef\tempurl%
\url{https://doi.org/10.1145/3517241}
\showDOI{\tempurl}


\bibitem[Gong et~al\mbox{.}(2025)]%
        {gong2025seradar}
\bibfield{author}{\bibinfo{person}{Danei Gong}, \bibinfo{person}{Naiyu Zheng}, \bibinfo{person}{Binbin Xie}, \bibinfo{person}{Jie Xiong}, \bibinfo{person}{Shuai Wang}, \bibinfo{person}{Yuguang Fang}, {and} \bibinfo{person}{Zhimeng Yin}.} \bibinfo{year}{2025}\natexlab{}.
\newblock \showarticletitle{{SeRadar}: Embracing Secondary Reflections for Human Sensing with {mmWave} Radar}. In \bibinfo{booktitle}{\emph{Proceedings of the 31st Annual International Conference on Mobile Computing and Networking (MobiCom '25)}}. \bibinfo{publisher}{ACM}, \bibinfo{address}{Hong Kong, China}, \bibinfo{pages}{231--246}.
\newblock
\urldef\tempurl%
\url{https://doi.org/10.1145/3680207.3723471}
\showDOI{\tempurl}


\bibitem[Guendel et~al\mbox{.}(2022)]%
        {guendel2022distributed}
\bibfield{author}{\bibinfo{person}{Ronny Guendel}, \bibinfo{person}{Francesco Fioranelli}, {and} \bibinfo{person}{Alexander Yarovoy}.} \bibinfo{year}{2022}\natexlab{}.
\newblock \showarticletitle{Distributed Radar Fusion and Recurrent Networks for Classification of Continuous Human Activities}.
\newblock \bibinfo{journal}{\emph{IET Radar, Sonar \& Navigation}} \bibinfo{volume}{16}, \bibinfo{number}{7} (\bibinfo{year}{2022}), \bibinfo{pages}{1144--1161}.
\newblock
\urldef\tempurl%
\url{https://doi.org/10.1049/rsn2.12249}
\showDOI{\tempurl}


\bibitem[Guendel et~al\mbox{.}(2024)]%
        {guendel2024multipath}
\bibfield{author}{\bibinfo{person}{Ronny~G. Guendel}, \bibinfo{person}{Nicolas~C. Kruse}, \bibinfo{person}{Francesco Fioranelli}, {and} \bibinfo{person}{Alexander Yarovoy}.} \bibinfo{year}{2024}\natexlab{}.
\newblock \showarticletitle{Multipath Exploitation for Human Activity Recognition Using a Radar Network}.
\newblock \bibinfo{journal}{\emph{IEEE Transactions on Geoscience and Remote Sensing}}  \bibinfo{volume}{62}, Article \bibinfo{articleno}{5103013} (\bibinfo{year}{2024}).
\newblock
\urldef\tempurl%
\url{https://doi.org/10.1109/TGRS.2024.3363631}
\showDOI{\tempurl}


\bibitem[Han et~al\mbox{.}(2025)]%
        {han2025robust}
\bibfield{author}{\bibinfo{person}{Weiqiao Han}, \bibinfo{person}{Kareeb Hasan}, {and} \bibinfo{person}{Mehmet~Rasit Yuce}.} \bibinfo{year}{2025}\natexlab{}.
\newblock \showarticletitle{A Robust Real-Time Multiuser Gesture Recognition System for Human--Computer Interaction Using {mmWave} Radar Sensors}.
\newblock \bibinfo{journal}{\emph{IEEE Transactions on Instrumentation and Measurement}}  \bibinfo{volume}{74} (\bibinfo{year}{2025}), \bibinfo{pages}{9525412}.
\newblock
\urldef\tempurl%
\url{https://doi.org/10.1109/TIM.2025.3582311}
\showDOI{\tempurl}


\bibitem[Hu et~al\mbox{.}(2023)]%
        {hu2023musefi}
\bibfield{author}{\bibinfo{person}{Jingzhi Hu}, \bibinfo{person}{Tianyue Zheng}, \bibinfo{person}{Zhe Chen}, \bibinfo{person}{Hongbo Wang}, {and} \bibinfo{person}{Jun Luo}.} \bibinfo{year}{2023}\natexlab{}.
\newblock \showarticletitle{{MUSE-Fi}: Contactless {MUti-person SEnsing} Exploiting Near-field {Wi-Fi} Channel Variation}. In \bibinfo{booktitle}{\emph{Proceedings of the 29th Annual International Conference on Mobile Computing and Networking (MobiCom)}}. \bibinfo{publisher}{ACM}, \bibinfo{address}{New York, NY, USA}, \bibinfo{pages}{1--15}.
\newblock
\urldef\tempurl%
\url{https://doi.org/10.1145/3570361.3613290}
\showDOI{\tempurl}


\bibitem[Isnaini et~al\mbox{.}(2026)]%
        {isnaini2026domain}
\bibfield{author}{\bibinfo{person}{Abdillah~Nur Isnaini}, \bibinfo{person}{Fiky~Y Suratman}, \bibinfo{person}{Khilda Afifah}, {et~al\mbox{.}}} \bibinfo{year}{2026}\natexlab{}.
\newblock \showarticletitle{Domain-Map Selection and Decision-Level Fusion for Lightweight FMCW Multi-Radar Human Activity Recognition}.
\newblock \bibinfo{journal}{\emph{IEEE Access}} (\bibinfo{year}{2026}).
\newblock


\bibitem[Jiang et~al\mbox{.}(2018)]%
        {jiang2018ei}
\bibfield{author}{\bibinfo{person}{Wenjun Jiang}, \bibinfo{person}{Chenglin Miao}, \bibinfo{person}{Fenglong Ma}, \bibinfo{person}{Shuochao Yao}, \bibinfo{person}{Yaqing Wang}, \bibinfo{person}{Ye Yuan}, \bibinfo{person}{Hongfei Xue}, \bibinfo{person}{Chen Song}, \bibinfo{person}{Xin Ma}, \bibinfo{person}{Dimitrios Koutsonikolas}, \bibinfo{person}{Wenyao Xu}, {and} \bibinfo{person}{Lu Su}.} \bibinfo{year}{2018}\natexlab{}.
\newblock \showarticletitle{Towards Environment Independent Device Free Human Activity Recognition}. In \bibinfo{booktitle}{\emph{Proceedings of the 24th Annual International Conference on Mobile Computing and Networking (MobiCom)}}. \bibinfo{publisher}{ACM}, \bibinfo{address}{New York, NY, USA}, \bibinfo{pages}{289--304}.
\newblock
\urldef\tempurl%
\url{https://doi.org/10.1145/3241539.3241548}
\showDOI{\tempurl}


\bibitem[Jin et~al\mbox{.}(2024)]%
        {jin2024rodar}
\bibfield{author}{\bibinfo{person}{Can Jin}, \bibinfo{person}{Xiangzhu Meng}, \bibinfo{person}{Xuanheng Li}, \bibinfo{person}{Jie Wang}, \bibinfo{person}{Miao Pan}, {and} \bibinfo{person}{Yuguang Fang}.} \bibinfo{year}{2024}\natexlab{}.
\newblock \showarticletitle{Rodar: Robust gesture recognition based on mmWave radar under human activity interference}.
\newblock \bibinfo{journal}{\emph{IEEE Transactions on Mobile Computing}} \bibinfo{volume}{23}, \bibinfo{number}{12} (\bibinfo{year}{2024}), \bibinfo{pages}{11735--11749}.
\newblock


\bibitem[Li et~al\mbox{.}(2025)]%
        {li2025medusa}
\bibfield{author}{\bibinfo{person}{Yilong Li}, \bibinfo{person}{Ramanujan~K. Sheshadri}, \bibinfo{person}{Karthik Sundaresan}, \bibinfo{person}{Eugene Chai}, \bibinfo{person}{Yijing Zeng}, \bibinfo{person}{Jayaram Raghuram}, {and} \bibinfo{person}{Suman Banerjee}.} \bibinfo{year}{2025}\natexlab{}.
\newblock \showarticletitle{{Medusa}: Scalable Multi-View Biometric Sensing in the Wild with Distributed {MIMO} Radars}. In \bibinfo{booktitle}{\emph{Proceedings of the 31st Annual International Conference on Mobile Computing and Networking (MobiCom '25)}}. \bibinfo{publisher}{ACM}, \bibinfo{address}{Hong Kong, China}.
\newblock
\urldef\tempurl%
\url{https://doi.org/10.1145/3680207.3723461}
\showDOI{\tempurl}


\bibitem[Lien et~al\mbox{.}(2016)]%
        {lien2016soli}
\bibfield{author}{\bibinfo{person}{Jaime Lien}, \bibinfo{person}{Nicholas Gillian}, \bibinfo{person}{M.~Emre Karagozler}, \bibinfo{person}{Patrick Amihood}, \bibinfo{person}{Carsten Schwesig}, \bibinfo{person}{Erik Olson}, \bibinfo{person}{Hakim Raja}, {and} \bibinfo{person}{Ivan Poupyrev}.} \bibinfo{year}{2016}\natexlab{}.
\newblock \showarticletitle{Soli: Ubiquitous Gesture Sensing with Millimeter Wave Radar}.
\newblock \bibinfo{journal}{\emph{ACM Transactions on Graphics}} \bibinfo{volume}{35}, \bibinfo{number}{4}, Article \bibinfo{articleno}{142} (\bibinfo{year}{2016}).
\newblock
\urldef\tempurl%
\url{https://doi.org/10.1145/2897824.2925953}
\showDOI{\tempurl}


\bibitem[Ma et~al\mbox{.}(2022)]%
        {ma2022involving}
\bibfield{author}{\bibinfo{person}{Junqi Ma}, \bibinfo{person}{Zhaoxin Chang}, \bibinfo{person}{Fusang Zhang}, \bibinfo{person}{Jie Xiong}, \bibinfo{person}{Jiazhi Ni}, \bibinfo{person}{Beihong Jin}, {and} \bibinfo{person}{Daqing Zhang}.} \bibinfo{year}{2022}\natexlab{}.
\newblock \showarticletitle{Involving Ultra-Wideband in Consumer-Level Devices into the Ecosystem of Wireless Sensing}. In \bibinfo{booktitle}{\emph{Proceedings of the 28th Annual International Conference on Mobile Computing and Networking (MobiCom '22)}}. \bibinfo{publisher}{ACM}.
\newblock
\urldef\tempurl%
\url{https://doi.org/10.1145/3495243.3558745}
\showDOI{\tempurl}


\bibitem[Ning et~al\mbox{.}(2026)]%
        {ning2026simultaneous}
\bibfield{author}{\bibinfo{person}{Wanru Ning}, \bibinfo{person}{Dariush Salami}, \bibinfo{person}{Hongliu Yang}, \bibinfo{person}{Yongtao Ma}, {and} \bibinfo{person}{Stephan Sigg}.} \bibinfo{year}{2026}\natexlab{}.
\newblock \showarticletitle{Simultaneous Multi-target Tracking and Gesture Recognition via Distributed Radar-Sensing Systems}. In \bibinfo{booktitle}{\emph{2026 IEEE International Conference on Smart Computing (SMARTCOMP)}}. \bibinfo{publisher}{IEEE}, \bibinfo{pages}{64--71}.
\newblock
\urldef\tempurl%
\url{https://doi.org/10.1109/SMARTCOMP69968.2026.00021}
\showDOI{\tempurl}


\bibitem[Palipana et~al\mbox{.}(2021)]%
        {palipana2021pantomime}
\bibfield{author}{\bibinfo{person}{Sameera Palipana}, \bibinfo{person}{Dariush Salami}, \bibinfo{person}{Luis~A. Leiva}, {and} \bibinfo{person}{Stephan Sigg}.} \bibinfo{year}{2021}\natexlab{}.
\newblock \showarticletitle{Pantomime: Mid-Air Gesture Recognition with Sparse Millimeter-Wave Radar Point Clouds}.
\newblock \bibinfo{journal}{\emph{Proceedings of the ACM on Interactive, Mobile, Wearable and Ubiquitous Technologies (IMWUT)}} \bibinfo{volume}{5}, \bibinfo{number}{1}, Article \bibinfo{articleno}{27} (\bibinfo{year}{2021}), \bibinfo{numpages}{27}~pages.
\newblock
\urldef\tempurl%
\url{https://doi.org/10.1145/3448110}
\showDOI{\tempurl}


\bibitem[Pallaprolu et~al\mbox{.}(2024)]%
        {pallaprolu2024crowd}
\bibfield{author}{\bibinfo{person}{Anurag Pallaprolu}, \bibinfo{person}{Phillip Peng}, \bibinfo{person}{Shaan Sandhu}, \bibinfo{person}{Winston Hurst}, {and} \bibinfo{person}{Yasamin Mostofi}.} \bibinfo{year}{2024}\natexlab{}.
\newblock \showarticletitle{Crowd analytics with a single mmwave radar}. In \bibinfo{booktitle}{\emph{Proceedings of the 30th Annual International Conference on Mobile Computing and Networking}}. \bibinfo{pages}{830--844}.
\newblock


\bibitem[Peng et~al\mbox{.}(2026)]%
        {peng2026enabling}
\bibfield{author}{\bibinfo{person}{Cheng Peng}, \bibinfo{person}{Jiawen Gai}, \bibinfo{person}{Kaiyan Cui}, \bibinfo{person}{Zhengxin Guo}, \bibinfo{person}{Yuanqing Zheng}, {and} \bibinfo{person}{Fu Xiao}.} \bibinfo{year}{2026}\natexlab{}.
\newblock \showarticletitle{Enabling robust multi-user multi-hand pose estimation with mmwave sensing}.
\newblock \bibinfo{journal}{\emph{IEEE Transactions on Mobile Computing}} (\bibinfo{year}{2026}).
\newblock


\bibitem[Pu et~al\mbox{.}(2013)]%
        {pu2013wisee}
\bibfield{author}{\bibinfo{person}{Qifan Pu}, \bibinfo{person}{Sidhant Gupta}, \bibinfo{person}{Shyamnath Gollakota}, {and} \bibinfo{person}{Shwetak Patel}.} \bibinfo{year}{2013}\natexlab{}.
\newblock \showarticletitle{Whole-Home Gesture Recognition Using Wireless Signals}. In \bibinfo{booktitle}{\emph{Proceedings of the 19th Annual International Conference on Mobile Computing and Networking (MobiCom)}}. \bibinfo{publisher}{ACM}, \bibinfo{address}{New York, NY, USA}.
\newblock
\urldef\tempurl%
\url{https://doi.org/10.1145/2500423.2500436}
\showDOI{\tempurl}


\bibitem[Sen et~al\mbox{.}(2024)]%
        {sen2024mars}
\bibfield{author}{\bibinfo{person}{Argha Sen}, \bibinfo{person}{Anirban Das}, \bibinfo{person}{Swadhin Pradhan}, {and} \bibinfo{person}{Sandip Chakraborty}.} \bibinfo{year}{2024}\natexlab{}.
\newblock \showarticletitle{Continuous Multi-user Activity Tracking via Room-Scale {mmWave} Sensing}. In \bibinfo{booktitle}{\emph{Proceedings of the 23rd ACM/IEEE International Conference on Information Processing in Sensor Networks (IPSN)}}. \bibinfo{pages}{163--175}.
\newblock
\urldef\tempurl%
\url{https://doi.org/10.1109/IPSN61024.2024.00018}
\showDOI{\tempurl}


\bibitem[Song et~al\mbox{.}(2026)]%
        {song2026multitarget}
\bibfield{author}{\bibinfo{person}{Yongkun Song}, \bibinfo{person}{Qingrong Yang}, \bibinfo{person}{Tianxing Yan}, \bibinfo{person}{Wenjie You}, \bibinfo{person}{Yifan Zhu}, {and} \bibinfo{person}{Tian Jin}.} \bibinfo{year}{2026}\natexlab{}.
\newblock \showarticletitle{Multi-Target Activity Recognition With {UWB} {MIMO} Radar Using Image-Domain Micro-{Doppler} Features and {RWANet}}.
\newblock \bibinfo{journal}{\emph{IEEE Transactions on Mobile Computing}} \bibinfo{volume}{25}, \bibinfo{number}{9} (\bibinfo{year}{2026}), \bibinfo{pages}{14592--14607}.
\newblock
\urldef\tempurl%
\url{https://doi.org/10.1109/TMC.2026.3682370}
\showDOI{\tempurl}


\bibitem[Sun et~al\mbox{.}(2026)]%
        {sun2026muldar}
\bibfield{author}{\bibinfo{person}{Xinghua Sun}, \bibinfo{person}{Qiancheng Li}, {and} \bibinfo{person}{Akshay Gadre}.} \bibinfo{year}{2026}\natexlab{}.
\newblock \showarticletitle{{MulDar}: Unleashing the Potential of Distributed {COTS} {mmWave} Radar by Exploiting Cross-Device Channels}. In \bibinfo{booktitle}{\emph{Proceedings of the 24th Annual International Conference on Mobile Systems, Applications and Services (MobiSys '26)}}. \bibinfo{publisher}{ACM}, \bibinfo{address}{Cambridge, United Kingdom}.
\newblock
\urldef\tempurl%
\url{https://doi.org/10.1145/3745756.3809206}
\showDOI{\tempurl}


\bibitem[{Texas Instruments}(2025)]%
        {ti_iwr6843}
\bibfield{author}{\bibinfo{person}{{Texas Instruments}}.} \bibinfo{year}{2025}\natexlab{}.
\newblock \bibinfo{title}{{IWR6843, IWR6443} Single-Chip 60- to 64-{GHz} {mmWave} Sensor}.
\newblock \bibinfo{howpublished}{Datasheet SWRS219F}.
\newblock
\urldef\tempurl%
\url{https://www.ti.com/lit/swrs219}
\showURL{%
\tempurl}


\bibitem[Vales et~al\mbox{.}(2024)]%
        {vales2024iot}
\bibfield{author}{\bibinfo{person}{Valent{\'\i}n~Barral Vales}, \bibinfo{person}{Tom{\'a}s Dom{\'\i}nguez-Bola{\~n}o}, \bibinfo{person}{Carlos~J Escudero}, {and} \bibinfo{person}{Jos{\'e}~A Garc{\'\i}a-Naya}.} \bibinfo{year}{2024}\natexlab{}.
\newblock \showarticletitle{An IoT system for smart building combining multiple mmWave FMCW radars applied to people counting}.
\newblock \bibinfo{journal}{\emph{IEEE Internet of Things Journal}} \bibinfo{volume}{11}, \bibinfo{number}{21} (\bibinfo{year}{2024}), \bibinfo{pages}{35306--35316}.
\newblock


\bibitem[Venkatnarayan et~al\mbox{.}(2018)]%
        {venkatnarayan2018wimu}
\bibfield{author}{\bibinfo{person}{Raghav~H. Venkatnarayan}, \bibinfo{person}{Griffin Page}, {and} \bibinfo{person}{Muhammad Shahzad}.} \bibinfo{year}{2018}\natexlab{}.
\newblock \showarticletitle{Multi-User Gesture Recognition Using {WiFi}}. In \bibinfo{booktitle}{\emph{Proceedings of the 16th Annual International Conference on Mobile Systems, Applications, and Services (MobiSys)}}. \bibinfo{publisher}{ACM}, \bibinfo{address}{New York, NY, USA}, \bibinfo{pages}{401--413}.
\newblock
\urldef\tempurl%
\url{https://doi.org/10.1145/3210240.3210335}
\showDOI{\tempurl}


\bibitem[Virmani and Shahzad(2017)]%
        {virmani2017wiag}
\bibfield{author}{\bibinfo{person}{Aditya Virmani} {and} \bibinfo{person}{Muhammad Shahzad}.} \bibinfo{year}{2017}\natexlab{}.
\newblock \showarticletitle{Position and Orientation Agnostic Gesture Recognition Using {WiFi}}. In \bibinfo{booktitle}{\emph{Proceedings of the 15th Annual International Conference on Mobile Systems, Applications, and Services (MobiSys)}}. \bibinfo{publisher}{ACM}, \bibinfo{address}{New York, NY, USA}, \bibinfo{pages}{252--264}.
\newblock
\urldef\tempurl%
\url{https://doi.org/10.1145/3081333.3081340}
\showDOI{\tempurl}


\bibitem[Wang et~al\mbox{.}(2026)]%
        {wang2026dynamic}
\bibfield{author}{\bibinfo{person}{Shengze Wang}, \bibinfo{person}{Mondher Bouazizi}, {and} \bibinfo{person}{Tomoaki Ohtsuki}.} \bibinfo{year}{2026}\natexlab{}.
\newblock \showarticletitle{Dynamic Local Range-Doppler Map and Controlled Feature Fusion for Continuous Human Activity Recognition on Variable Multi-node Radars}.
\newblock \bibinfo{journal}{\emph{IEEE Internet of Things Journal}} (\bibinfo{year}{2026}).
\newblock


\bibitem[Waqar et~al\mbox{.}(2023)]%
        {waqar2023direction}
\bibfield{author}{\bibinfo{person}{Sahil Waqar}, \bibinfo{person}{Muhammad Muaaz}, {and} \bibinfo{person}{Matthias P{\"a}tzold}.} \bibinfo{year}{2023}\natexlab{}.
\newblock \showarticletitle{Direction-independent human activity recognition using a distributed MIMO radar system and deep learning}.
\newblock \bibinfo{journal}{\emph{IEEE Sensors Journal}} \bibinfo{volume}{23}, \bibinfo{number}{20} (\bibinfo{year}{2023}), \bibinfo{pages}{24916--24929}.
\newblock


\bibitem[Wilson and Patwari(2010)]%
        {wilson2010radio}
\bibfield{author}{\bibinfo{person}{Joey Wilson} {and} \bibinfo{person}{Neal Patwari}.} \bibinfo{year}{2010}\natexlab{}.
\newblock \showarticletitle{Radio Tomographic Imaging with Wireless Networks}.
\newblock \bibinfo{journal}{\emph{IEEE Transactions on Mobile Computing}} \bibinfo{volume}{9}, \bibinfo{number}{5} (\bibinfo{year}{2010}), \bibinfo{pages}{621--632}.
\newblock
\urldef\tempurl%
\url{https://doi.org/10.1109/TMC.2009.174}
\showDOI{\tempurl}


\bibitem[Xiao et~al\mbox{.}(2021)]%
        {xiao2021onefi}
\bibfield{author}{\bibinfo{person}{Rui Xiao}, \bibinfo{person}{Jianwei Liu}, \bibinfo{person}{Jinsong Han}, {and} \bibinfo{person}{Kui Ren}.} \bibinfo{year}{2021}\natexlab{}.
\newblock \showarticletitle{{OneFi}: One-Shot Recognition for Unseen Gesture via {COTS} {WiFi}}. In \bibinfo{booktitle}{\emph{Proceedings of the 19th ACM Conference on Embedded Networked Sensor Systems (SenSys '21)}}. \bibinfo{publisher}{ACM}.
\newblock
\urldef\tempurl%
\url{https://doi.org/10.1145/3485730.3485936}
\showDOI{\tempurl}


\bibitem[Xue et~al\mbox{.}(2022)]%
        {xue2022m4esh}
\bibfield{author}{\bibinfo{person}{Hongfei Xue}, \bibinfo{person}{Qi Cao}, \bibinfo{person}{Yan Ju}, \bibinfo{person}{Haochen Hu}, \bibinfo{person}{Haoyu Wang}, \bibinfo{person}{Aidong Zhang}, {and} \bibinfo{person}{Lu Su}.} \bibinfo{year}{2022}\natexlab{}.
\newblock \showarticletitle{{M4esh}: {mmWave}-Based {3D} Human Mesh Construction for Multiple Subjects}. In \bibinfo{booktitle}{\emph{Proceedings of the 20th ACM Conference on Embedded Networked Sensor Systems (SenSys '22)}}. \bibinfo{publisher}{ACM}.
\newblock
\urldef\tempurl%
\url{https://doi.org/10.1145/3560905.3568545}
\showDOI{\tempurl}


\bibitem[Yu et~al\mbox{.}(2022)]%
        {yu2022sodar}
\bibfield{author}{\bibinfo{person}{Zhiwen Yu}, \bibinfo{person}{Dong Zhang}, \bibinfo{person}{Zhu Wang}, \bibinfo{person}{Qi Han}, \bibinfo{person}{Bin Guo}, {and} \bibinfo{person}{Qi Wang}.} \bibinfo{year}{2022}\natexlab{}.
\newblock \showarticletitle{SoDar: Multitarget gesture recognition based on SIMO doppler radar}.
\newblock \bibinfo{journal}{\emph{IEEE Transactions on Human-Machine Systems}} \bibinfo{volume}{52}, \bibinfo{number}{2} (\bibinfo{year}{2022}), \bibinfo{pages}{276--289}.
\newblock


\bibitem[Zhang et~al\mbox{.}(2022b)]%
        {zhang2022quantifying}
\bibfield{author}{\bibinfo{person}{Shujie Zhang}, \bibinfo{person}{Tianyue Zheng}, \bibinfo{person}{Hao Wang}, \bibinfo{person}{Zhe Chen}, {and} \bibinfo{person}{Jun Luo}.} \bibinfo{year}{2022}\natexlab{b}.
\newblock \showarticletitle{Quantifying the Physical Separability of {RF}-Based Multi-Person Respiration Monitoring via {SINR}}. In \bibinfo{booktitle}{\emph{Proceedings of the 20th ACM Conference on Embedded Networked Sensor Systems (SenSys '22)}}. \bibinfo{publisher}{ACM}.
\newblock
\urldef\tempurl%
\url{https://doi.org/10.1145/3560905.3568513}
\showDOI{\tempurl}


\bibitem[Zhang et~al\mbox{.}(2022a)]%
        {zhang2022synmotion}
\bibfield{author}{\bibinfo{person}{Xiaotong Zhang}, \bibinfo{person}{Zhenjiang Li}, {and} \bibinfo{person}{Jin Zhang}.} \bibinfo{year}{2022}\natexlab{a}.
\newblock \showarticletitle{Synthesized Millimeter-Waves for Human Motion Sensing}. In \bibinfo{booktitle}{\emph{Proceedings of the 20th ACM Conference on Embedded Networked Sensor Systems (SenSys '22)}}. \bibinfo{publisher}{ACM}.
\newblock
\urldef\tempurl%
\url{https://doi.org/10.1145/3560905.3568542}
\showDOI{\tempurl}


\bibitem[Zheng et~al\mbox{.}(2021)]%
        {zheng2021siwa}
\bibfield{author}{\bibinfo{person}{Tianyue Zheng}, \bibinfo{person}{Zhe Chen}, \bibinfo{person}{Jun Luo}, \bibinfo{person}{Li Ke}, \bibinfo{person}{Chaoyang Zhao}, {and} \bibinfo{person}{Yaowen Yang}.} \bibinfo{year}{2021}\natexlab{}.
\newblock \showarticletitle{{SiWa}: See into Walls via Deep {UWB} Radar}. In \bibinfo{booktitle}{\emph{Proceedings of the 27th Annual International Conference on Mobile Computing and Networking (MobiCom '21)}}. \bibinfo{publisher}{ACM}.
\newblock
\urldef\tempurl%
\url{https://doi.org/10.1145/3447993.3483258}
\showDOI{\tempurl}


\bibitem[Zheng et~al\mbox{.}(2019)]%
        {zheng2019widar}
\bibfield{author}{\bibinfo{person}{Yue Zheng}, \bibinfo{person}{Yi Zhang}, \bibinfo{person}{Kun Qian}, \bibinfo{person}{Guidong Zhang}, \bibinfo{person}{Yunhao Liu}, \bibinfo{person}{Chenshu Wu}, {and} \bibinfo{person}{Zheng Yang}.} \bibinfo{year}{2019}\natexlab{}.
\newblock \showarticletitle{Zero-Effort Cross-Domain Gesture Recognition with {Wi-Fi}}. In \bibinfo{booktitle}{\emph{Proceedings of the 17th Annual International Conference on Mobile Systems, Applications, and Services (MobiSys)}}. \bibinfo{publisher}{ACM}, \bibinfo{address}{New York, NY, USA}, \bibinfo{pages}{313--325}.
\newblock
\urldef\tempurl%
\url{https://doi.org/10.1145/3307334.3326081}
\showDOI{\tempurl}


\bibitem[Zhou et~al\mbox{.}(2025)]%
        {mmmulti2025}
\bibfield{author}{\bibinfo{person}{Rui Zhou}, \bibinfo{person}{Songlin Li}, \bibinfo{person}{Hongwang Zhang}, \bibinfo{person}{Chenxu Liu}, {and} \bibinfo{person}{Jiajun Sun}.} \bibinfo{year}{2025}\natexlab{}.
\newblock \showarticletitle{{mmMulti}: Multi-person Action Recognition Based on Multi-task Learning Using Millimeter Waves}.
\newblock \bibinfo{journal}{\emph{Proceedings of the ACM on Interactive, Mobile, Wearable and Ubiquitous Technologies}} \bibinfo{volume}{9}, \bibinfo{number}{2} (\bibinfo{year}{2025}), \bibinfo{pages}{1--25}.
\newblock
\urldef\tempurl%
\url{https://doi.org/10.1145/3729461}
\showDOI{\tempurl}


\bibitem[Zhu et~al\mbox{.}(2022)]%
        {zhu2022continuous}
\bibfield{author}{\bibinfo{person}{Simin Zhu}, \bibinfo{person}{Ronny~Gerhard Guendel}, \bibinfo{person}{Alexander Yarovoy}, {and} \bibinfo{person}{Francesco Fioranelli}.} \bibinfo{year}{2022}\natexlab{}.
\newblock \showarticletitle{Continuous human activity recognition with distributed radar sensor networks and CNN--RNN architectures}.
\newblock \bibinfo{journal}{\emph{IEEE Transactions on Geoscience and Remote Sensing}}  \bibinfo{volume}{60} (\bibinfo{year}{2022}), \bibinfo{pages}{1--15}.
\newblock


\end{thebibliography}
\end{document}